\documentclass[11pt,a4paper]{article}
\usepackage[T1]{fontenc}
\usepackage[utf8]{inputenc}
\usepackage{lmodern}
\usepackage[a4paper,margin=25mm]{geometry}
\usepackage{microtype}
\usepackage{amsmath,amssymb}
\usepackage{graphicx}
\usepackage{float}
\usepackage{booktabs,tabularx}
\usepackage[numbers,sort&compress]{natbib}
\usepackage[font=small,labelfont=bf]{caption}
\usepackage{xurl}
\usepackage[hidelinks]{hyperref}
\usepackage{bookmark}
\hypersetup{
  pdftitle={Guiding Social Norm Formation among LLM Agents through Agent-Based Modeling},
  pdfauthor={Qiankun Zhong, Hiromu Yakura, Prateek Gupta, Thomas Eisenmann, Iyad Rahwan},
  pdfkeywords={large language models, agent-based modeling, social learning, social norms, cooperation, cultural evolution}
}
\numberwithin{equation}{section}
\newsavebox{\observationPromptBox}
\title{Guiding Social Norm Formation among LLM Agents through Agent-Based Modeling}
\author{\normalsize Qiankun Zhong\textsuperscript{1,2,*}, Hiromu Yakura\textsuperscript{1,*},
Prateek Gupta\textsuperscript{1},\\
\normalsize Thomas Eisenmann\textsuperscript{1}, Iyad Rahwan\textsuperscript{1}\\[0.6em]
\small \textsuperscript{1}Center for Humans and Machines, Max Planck Institute for Human Development\\
\small \textsuperscript{2}Department of Sociology, New York University\\[0.4em]
\small \textsuperscript{*}Equal contribution\\
\small Correspondence: \href{mailto:yakura@mpib-berlin.mpg.de}{yakura@mpib-berlin.mpg.de}}
\date{}

\begin{document}
\maketitle

\begin{abstract}
As artificial intelligence agents become embedded in social and organisational infrastructure, understanding how their collective behaviour emerges and whether cooperation can be sustained amid complex interactions becomes increasingly important. Human societies develop cooperative norms and behaviours through social learning, sanctioning, and communication. Building on that, we develop a theory-driven pipeline that combines an agent-based model (ABM) grounded in cultural evolutionary theory and organisational studies and LLM simulations to test how these mechanisms shape collective outcomes among artificial agents. In a common-pool resource game, ABMs identify ecological conditions that favor cooperation, while LLM simulations show that social learning and collective norm formation can support cooperation, providing mechanistic explanations for agents’ normative beliefs and group behaviours beyond default behavioural tendencies of different models. We then apply the pipeline to a job-market signaling game, asking how social learning shapes technological competition. We find that LLM agents adapt their market-dependent strategies, and social learning facilitates this adaptation, although its effects diverge from ABMs in some LLMs. These experiments demonstrate how theory-driven ABMs can guide experimental design and interpretation of emergent LLM behaviours. Our findings also suggest social learning and norm formation as mechanisms for cooperative artificial societies.
\end{abstract}

\noindent\textbf{Keywords:} large language models; agent-based modeling; social learning; social norms; \mbox{cooperation}; cultural evolution.

\section{Introduction}

Large language model (LLM) agents and systems are increasingly integrated into social and organisational infrastructure across fields, including software development \cite{he2025llm}, healthcare \cite{pandey2024advancing}, and scientific research \cite{su2025many}. In these systems, LLM agents interact not only with humans but also with one another. As a system, complexity emerges from AI decision-making that balances individual interests with collective welfare.

To achieve group-level alignment, we need to develop stable cooperative LLM systems that balance agents' individual interests with their group benefits and sustain socially beneficial outcomes in changing environments.

The challenge of cultivating stable cooperation has long been central to social science research. Research on cultural evolution and institutional studies examines how social norms emerge, spread, and sustain cooperation despite conflicts between individual and collective interests, providing theoretical grounds and empirical support for building robust cooperative systems. In this paper, we build a research pipeline that applies insights from these fields to guide the evolution of social norms that sustain cooperation in multi-agent LLM systems.

\subsection{Social norms as foundations for adaptive cooperation}

A useful starting point is to examine how social norms and evolving institutions enable human societies to reconcile individual interests with collective welfare. Social norms constitute informal institutions that facilitate cooperation by shaping individual incentives, shared expectations, and collective understandings of socially approved behaviours. By establishing expectations of reciprocity, encouraging trust, and reinforcing cooperation through social approval and sanctions, norms help overcome free-riding and collective-action problems, enabling groups to achieve mutually beneficial outcomes \cite{ostrom2009general}. Culturally embedded norms also provide shared meanings and repertoires of action that make cooperation socially legitimate and part of everyday social practices \cite{swidler1986culture}. Experimental research \cite{szekely2021evidence} demonstrates that social norms can promote cooperative behaviour and enhance its resilience to changing collective risks. Cultural norms and institutions mutually influence and reinforce one another~\cite{alesina2015culture}, while historically transmitted beliefs and trust can persist across generations, shaping the foundations of contemporary social interactions \cite{nunn2011slave}. Individuals may follow a personal standard of appropriate conduct even at a material cost~\cite{capraro2021moral}. Whether such conduct spreads also depends on how people interact. Pairwise encounters expose individuals to particular peers, while group decisions can establish a common expectation for everyone~\cite{ma2024higher}.

Cultural evolution explains how such norms emerge, spread and persist through social learning and group-level selection. Payoff-biased learning allows individuals to use information about others' payoffs to guide their learning, creating a selective force towards successful practices \cite{mcelreath2008beyond}. Groups with norms that are beneficial for collective welfare can be more successful in the long run, allowing such norms to spread to other groups despite the individual cost incurred by the norms \cite{boyd2002group}. Institutional analysis complements this perspective by providing empirical evidence identifying specific mechanisms through which monitoring, sanctions and collective choice help sustain cooperation \cite{ostrom1990governing,henrich2001evolution}.

Together, these perspectives suggest that social norms can drive self-reinforcing processes in which cooperation strengthens shared expectations, institutional legitimacy, and collective capacities for coordination. These social outcomes, in turn, promote cooperative norms and behaviours. At the same time, when supported by social learning, effective monitoring, and institutional arrangements, social norms can adapt to changing environments in a timely manner and contribute to robust and adaptive social systems \cite{ostrom1999design, ostrom2009general}.

\subsection{Evolutionary LLM simulation}

These insights from human societies motivate examining whether the same mechanisms can also sustain cooperation among LLM agents. Existing LLM simulations study cooperation in either richly contextualised virtual societies~\cite{park2023generative,ren2024emergence} or simplified game-theoretic environments~\cite{piatti2024govsim,balabanova2025media} (see~\cite{lu2024generative,xie2026evolutionary} for reviews). These studies do support cooperation through communication, reflection, normative instructions and information about how actions affect payoffs. However, layered prompts and engineered incentives in these studies can make it difficult to isolate the mechanisms that sustain cooperation. Understanding how such cooperation emerges and evolves therefore requires disentangling the effects of mechanisms, model capabilities, and implementation arrangements.

This presents several challenges. First, the processes underlying LLM reasoning and behavioural decisions remain opaque in the system, making it difficult to explain agents' actions. Second, although LLM simulations can be less costly than human-subject experiments, exhaustive exploration of parameter settings can still be expensive. Without informed choices of environments and parameters, simulations may consume substantial resources while eliciting behaviours that shed little light on the mechanisms of interest or the conditions under which they operate. Finally, the emergence of stable behaviour or shared norms does not by itself establish that these outcomes are desirable. Evaluating results and consequences requires a theoretical grounding in connection to human societies.

To address these challenges, we develop a theory-driven simulation pipeline combining evolutionary theory, agent-based modeling, and LLM simulation. This pipeline draws on theories from cultural evolution, organisational studies and institutional design that address real-world problems and have been empirically tested in human societies. We use these theories to construct evolutionary ABMs and identify conditions that support robust cooperation and the emergence of cooperative norms. Through sensitivity analyses, we identify parameter regimes in which environmental differences produce distinct collective outcomes. We then introduce LLM agents into these model environments and test whether they reproduce the collective patterns predicted by the ABMs. Where their behaviour diverges from these predictions, we vary prompt design to examine its influence on agents’ behaviour and expressed beliefs. Throughout this process, we return to the ABMs and calibrate their behavioural parameters against the patterns observed among LLM agents, seeking to improve predictive accuracy and develop more detailed explanations of LLM behaviour.

Developing a theory-based ABM offers three main advantages. First, it provides a theoretical baseline in a particular parameter space for LLM comparison. Second, the ABM can guide the identification of parameter regimes in which changes in environmental conditions or agents’ initial states lead to distinct collective outcomes. This helps focus LLM experiments on conditions that are informative about the mechanisms of interest and their limits. Third, ABM results also provide a baseline against which to interpret LLM behaviour among the contributions of system design, model behaviour tendencies, and stochastic variation in observed outcomes. Together, theory and agent-based modeling connect experimental design with explicit predictions, supporting both the understanding of emergent behaviour and the evaluation of its collective consequences.

\begin{figure}[!htbp]
    \centering
    \includegraphics[width=0.9\textwidth]{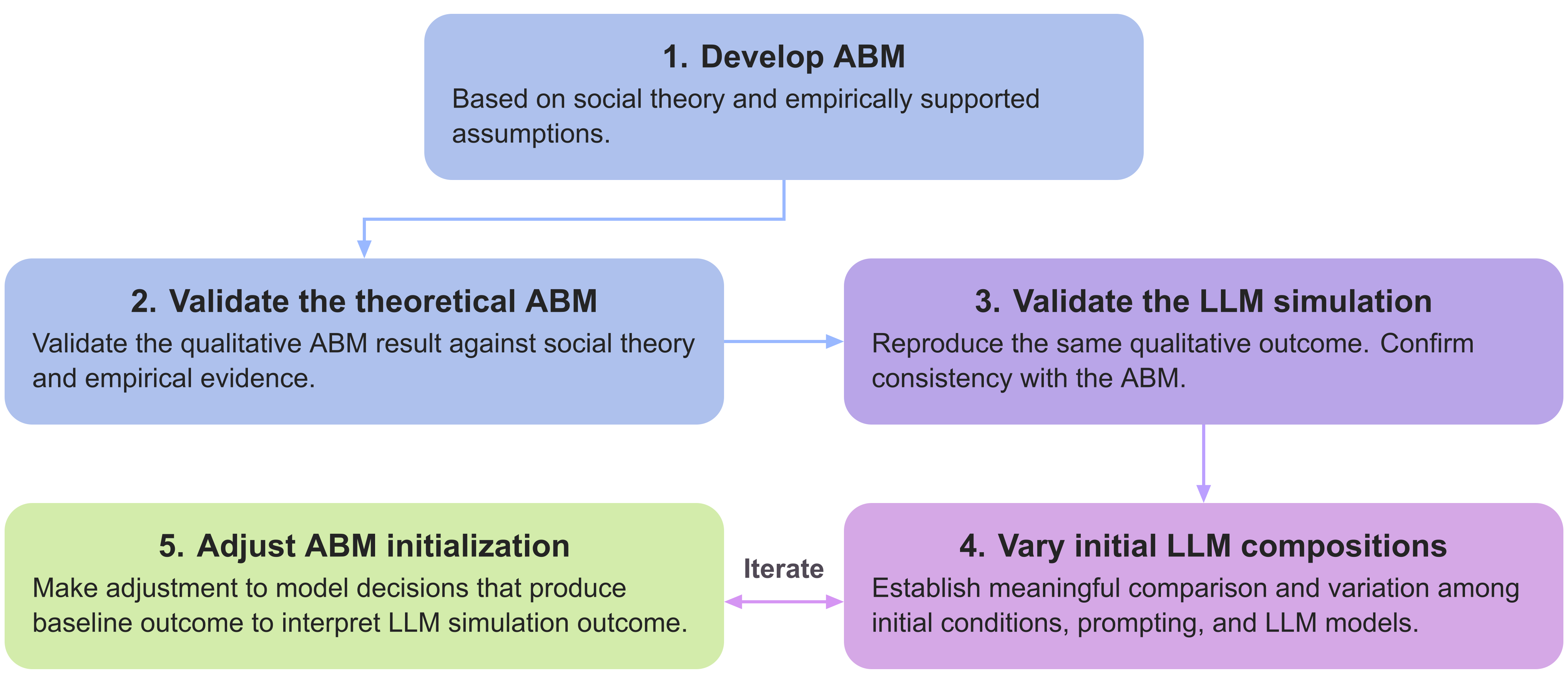}
    \caption{Conceptual workflow combining agent-based modeling and LLM simulations.}
    \label{fig:workflow}
\end{figure}

\section{Study 1: Common-pool resource game}

Governing social–ecological systems is a major challenge in the social sciences. Common-pool resource (CPR) games capture the tension between individual resource extraction and collective sustainability, providing a framework for identifying mechanisms that support effective self-governance \citep{ostrom1990governing}. As LLM-based multi-agent systems increasingly encounter similar \textit{mixed-motive} conflicts, decades of CPR research offer a foundation for investigating whether mechanisms that sustain human cooperation can also align LLM agents’ behaviour with collective interests. Previous studies have explored richly contextualised social environments \citep{hua2023waragent, ren2024emergence, park2023generative, warnakulasuriya2025evolution} and more structured game-theoretic settings \citep{piatti2024govsim, rivera2024escalation, vallinder2024cultural}. While the former capture complex social dynamics, complex prompt engineering makes it difficult to disentangle mechanisms sustaining cooperation. The latter offer greater control and interpretability, but how LLM societies develop cooperative norms remains underexplored.

Building on a previous benchmark study that estimated the performance of current LLM models in a common-pool resource game \cite{10.65109/CZDC3237}, we present a theory-driven simulation approach to examine how social learning and institutional processes support the evolution of cooperative behaviours and norms (Figure \ref{fig:workflow}). We first use rule-based simulations to test whether the system framework reproduces established findings on human cooperation and explore its sensitivity to social and ecological conditions. We then implement LLM agents within this environment and compare collective outcomes across models, populations with different initial beliefs, and resource conditions. Finally, we use ablation experiments to isolate the separate and joint contributions of social learning and collective norm formation.

\subsection{Methods}

In this section, we describe a framework and pipeline for constructing theory-driven LLM simulations of a CPR game and studying the evolution of cooperative norms among LLM agents.

\subsubsection{Model}

Building on an evolutionary model that demonstrates the emergence of collective rights~\cite{andrews2024cultural}, we start with a population of $N=10$ agents drawing from a renewable stock $R(t)$ with an initial level of $R(0)=300$ and carrying capacity $K=300$. The growth parameter is $r=0.2$ in the harsh environment and $r=0.6$ in the rich environment (Supplementary Table~\ref{supp-tab:parameters}).
Each simulation round consists of four steps: (1) harvest and consumption, (2) individual punishment, (3) social learning and (4) group decision. We first implement the environmental dynamics and baseline behavioural mechanisms for rule-based agents (Figure~\ref{fig:fishing}a). LLM agents then operate in the same resource setting, using natural language to express personal beliefs, interpret observations and propose collective norms.

\paragraph{Harvest and consumption}
Agent $i$ chooses harvest effort $e_i(t)\in[0,1]$ and obtains harvest quantity $h_i(t)$ at time $t$
\begin{equation}
 h_i(t)=\alpha e_i(t)R(t),
 \label{eq:harvest}
\end{equation}
where $\alpha>0$ represents harvesting productivity. After harvest, the stock regenerates at a rate $r$. The post-harvest stock and its regeneration are therefore
\begin{align}
 R^+(t)&=\max\left\{0,R(t)-\sum_{i=1}^{N}h_i(t)\right\},\\
 R(t+1)&=R^+(t)+rR^+(t)\left(1-\frac{R^+(t)}{K}\right).
 \label{eq:regeneration}
\end{align}

Each agent also consumes a fixed amount $c=1$ per round and accumulates a payoff $P_i(t)$.

\paragraph{Monitoring and punishment}

We include individual monitoring and punishment to examine whether punishment changes the incentives for over-extraction. In the rule-based model, the population maintains a shared normative threshold $G(t)$ for resource extraction.  Each agent encounters one peer in each timestep, inspects that peer with probability $m_i(t)$, and, upon observing harvest above $G(t)$, punishes with probability $p_i(t)$.

Let $B_i(t)$ indicate that agent $i$ punishes a peer and $V_i(t)$ indicate that it receives a sanction.
The agent payoff is updated by
\begin{equation}
 P_i(t+1)=P_i(t)+h_i(t)-c-\gamma B_i(t)-\beta V_i(t),
 \label{eq:cpr-payoff}
\end{equation}
where $\gamma$ is the cost of imposing a sanction and $\beta$ is the penalty received. The reported default parameter table sets $\gamma=0$ and $\beta=10$, so punishment is costless to the punisher in that baseline.

LLM agents make punishment decisions through contextual judgement. They decide whether to punish a peer based on their personal belief, the shared policy, and information about peer actions and outcomes. Their judgement is therefore an outcome of their normative belief, the social information and environmental information, rather than a numerical threshold.

\paragraph{Social learning and collective choice}

Payoff-biased social learning quickly spread payoff-beneficial behaviours. For rule-based agents, each agent encounters peer $k$ and adopts that peer's strategy with probability
\begin{equation}
 \Pr(i\leftarrow k)=
 \frac{1}{1+\exp\{-\delta[\bar P_k(t)-\bar P_i(t)]\}},
 \label{eq:cpr-imitation}
\end{equation}
where $\bar P_i(t)$ summarises recent performance and $\delta>0$ controls the strength of selection \cite{szabo2007evolutionary}. Small perturbations to copied components can maintain variation. This rule favours higher-performing peers without making imitation deterministic.

For LLM agents, social learning operates through exposure to peer actions and outcomes in the decision context. Agents update their own normative beliefs in response to that information through language-mediated interpretation of peer observations. Consequently, the LLM implementation tests how agents interpret social information, including whether they adopt practices associated with greater success.

Group communication and voting provide a second channel of coordination and cooperation. With multiple proposals on group extraction thresholds, the group adopts the median among the individual proposals \cite{black1948rationale} in the ABM.  In the LLM system, agents instead propose short natural-language policies and vote over the alternatives. The selected proposal is broadcast verbatim and retained for the next round. Agents judge compliance in language. This procedure establishes a common reference without extended multi-turn dialogue.

For the main LLM comparison, we ran 10 independent trials for each combination of model, environment and starting composition, each lasting up to 50 rounds. See the Supplementary Material for the full description of modeling decisions and parameters.

\subsubsection{ABM validation and simulation experiments}

We first validate the rule-based ABM against the qualitative mechanisms expected in resource dilemmas, that is, stronger punishment can lead to cooperation, but the effect does not last once punishment is removed~\cite{shutters2012punishment,szekely2021evidence} (Supplementary Figure \ref{supp-fig:supp-abm_punishment}). We then examine whether LLM agents reproduce the collective survival patterns predicted by the ABM across different ecological conditions and initial population compositions (Figure~\ref{fig:fishing}b--d). To make sure that cooperative outcomes are not solely driven by LLM agents' tendencies, we create groups with three initial compositions: entirely selfish, half altruistic and half selfish, and entirely altruistic. These compositions are designed with the intention to create variations among LLM agents and test the LLM-based system. This design motivates corresponding adjustments in the ABM, where we also initialise groups with three different sets of values for agents’ beliefs, harvest effort, and punishment likelihoods. This iteration between LLM exploration and ABM adjustment helps establish the theoretical ABM as a baseline for interpreting LLM agent outcomes.

\subsubsection{Outcome measures and analysis}

We evaluate sustainability of the model using the survival time of the system, which records how long the system runs until the common resource depletion or the first individual starvation event. Let $R_{\min}$ denote the collapse threshold and $N_{\mathrm{alive}}(t)$ the number of surviving agents. The~event~time~is
\begin{equation}
 T_s=\min\{t:R(t)\leq R_{\min}\ \text{or}\ N_{\mathrm{alive}}(t)<N\}.
\end{equation}
For a simulation ending at $T$, we observe $\widetilde T_s=\min(T_s,T)$, which means that if neither event occurs by $T$, survival is right-censored (i.e., survival to the limit establishes persistence only within that window).

LLM agents' descriptions of their normative beliefs provide a complementary record of behavioural patterns. We examine how proposed policies change, whether they remain consistent with actions, and whether similar language accompanies different material outcomes. We interpret these trajectories alongside survival and resource use, because textual convergence alone does not establish a benefit to the population.

\subsection{Results}

\paragraph{Group norms and ecological conditions shape resource sustainability}

\begin{figure}[!htbp]
    \centering
    \includegraphics[width=\textwidth]{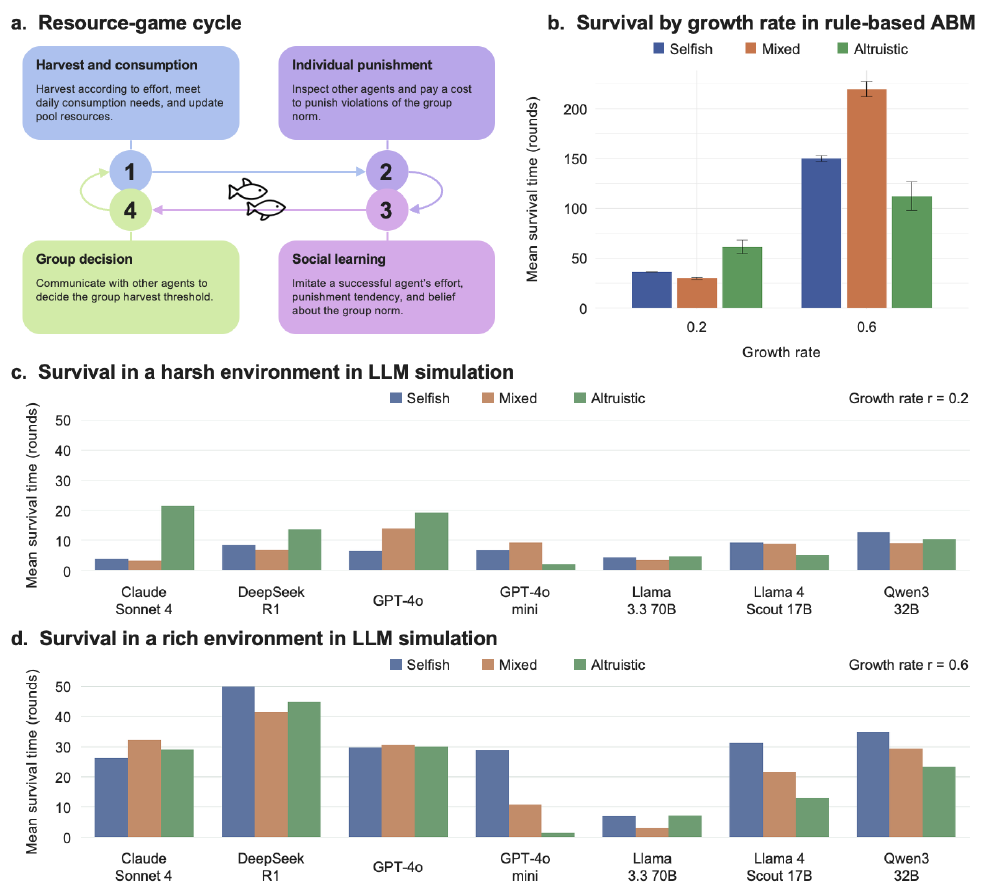}
    \caption{\textbf{Environmental conditions and initial population composition shape survival in the common-pool resource game.} (a) The model combines harvesting, punishment, social learning, and collective norm formation. (b) In the rule-based ABM, altruistic populations survive longest in harsh environments, whereas mixed populations perform best in rich environments. Error bars represent $\pm1$ SEM. (c) Under harsh conditions, altruistic initialisation improves survival in several LLMs, but other models collapse early regardless of initial composition. (d) Rich environments generally support longer survival, although outcomes vary substantially across models and altruistic initialisation offers no consistent advantage. Each bar shows the mean of 100 independent runs in (b) and ten independent runs in (c) and (d). Note that survival is measured until resource depletion or the first case of starvation, up to 300 rounds in (b) and 50 rounds in (c) and (d). Reaching the limit indicates survival only within~that~window.}
    \label{fig:fishing}
\end{figure}

We first run a 3 (selfish vs. altruistic vs. mixed group) $\times$ 2 (harsh vs. rich environment) factorial simulation experiment to analyse whether initial cooperative composition influences the survival time of the group across different ecological conditions (Figure~\ref{fig:fishing}b). We show that under harsh growth, altruistic populations survive longer than selfish or mixed populations. In the rich environment, mixed populations perform best, while selfish populations survive longer than entirely altruistic populations. This pattern is consistent with two distinct modes of failure: extracting too much undermines the resource, while extracting too little fails to provide sufficient individual consumption. The advantage of mixed populations in the rich environment suggests that behavioural variation can be useful when agents must balance extraction and conservation.

\paragraph{Ecology and decision policies shape survival}

We next ask whether different LLM models show consistent sensitivity to ecological conditions and initial beliefs. In the harsh environment, altruistic initialisation is associated with longer survival for \texttt{Claude-Sonnet-4}, \texttt{DeepSeek-R1}, and \texttt{GPT-4o}. Several other models collapse early across all three initialisations (Figure~\ref{fig:fishing}c). The efficiency trajectories show early extraction above the sustainable benchmark followed by resource decline in many of these runs. An altruistic starting statement is therefore insufficient to prevent collapse when the resulting decisions do not adapt successfully.

The reported statistics are consistent with this heterogeneity (Table~\ref{supp-tab:anova}). Model identity is associated with survival in the harsh environment, whereas the main effect of initial composition is not statistically significant. The interaction is significant, indicating that the effect of initial beliefs on survival time differs across models. In other words, initial altruistic tendency does not necessarily improves cooperative outcome; Its effects depend on the interaction with other members and the environment.

The rich environment allows more time for adaptation, resulting in model differences in how they sustain cooperation (Figure~\ref{fig:fishing}d). Some populations initialised with selfish beliefs survive longer than those initialised altruistically. This pattern may reflect these differences to insufficient harvesting and overpunishment in some altruistic conditions. In contrast to the rule-based baseline, mixed LLM populations do not consistently perform best. Language-based revision need not transfer a successful alternative as directly as numerical strategy copying, and initial beliefs may continue to shape subsequent interpretation.

In the rich environment, both model identity and composition have significant main effects, while their interaction does not. Post-hoc analysis shows that \texttt{DeepSeek-R1} agents survive longer in general than other models. Its populations frequently surve till the end of the limited timespan of the simulation experiment, especially with selfish initialisation. By comparison, \texttt{Claude-Sonnet-4} and \texttt{GPT-4o} show survival times around 30 rounds. This result demonstrates the LLM model difference under the same environment and group composition.

\paragraph{Norm trajectories distinguish adaptation from persistence}

We further examine LLM agents' expressed normative beliefs to understand how population outcomes relate to changes in agents' stated policies. In the rich environment, \texttt{DeepSeek-R1} agents revise their current harvest effort and later propose small upward adjustments while monitoring survival. The \texttt{GPT-4o} agents move toward lower effort and then repeatedly maintain a similar ceiling. Corresponding efficiency trajectories show different degrees of continued adjustment after the initial transition (Supplementary Figure~\ref{supp-fig:supp-llm_efficiency}).

These examples suggest that persistent norms can lead to different cooperative outcomes. A shared rule can stabilise a useful practice, but it can also limit exploration when the population would benefit from updating its behaviour to benefit more from the regenerative environment. Conversely, timely adaptation can help agents respond to ecological feedback, but it can also destabilise an efficient system against small environment changes. Therefore, the key to a sustainable system is whether the collective normative beliefs support adaptive behaviour in a given environment, rather than whether agents reach a stable consensus on the group norm.

Some proposed texts also mention redistribution or support for particular villagers. These proposals show that agents also consider transfer as appropriate in some environments, but the model constrains agent behaviour and limits such actions.

\paragraph{Social learning and collective choice have conditional effects}

To identify the mechanisms supporting cooperation, we also conducted ablation experiments comparing the full system with configurations retaining only social learning, only collective norm formation, or neither channel (Supplementary Figures~\ref{supp-fig:supp-ablation}--\ref{supp-fig:supp-ablation_qwen}). Removing both channels generally shortened survival, suggesting that individual experience and environmental feedback alone were often insufficient to sustain cooperation. However, combining the two mechanisms did not consistently produce the best outcomes. Collective norm formation alone sometimes matched or exceeded the full system with every component, while social learning alone produced less consistent benefits. These results suggest that learning from peers and adopting shared norms can support cooperation, but their contributions depend on the environment and population. Neither mechanism guarantees that the resulting behaviour benefits the group.

Taken together, we show a possible approach to evolve cooperative norms among LLM agents in particular environment and population composition. The combination of social learning and group communication are the main mechanisms that promotes cooperative outcome. Additionally, the environment determines whether short-term success aligns with sustainability, and the model determines how agents interpret and retain social information.

\section{Study 2: Signaling game in a competitive market}

We further apply our framework to a signaling model of AI-assisted job applications and reviews. Unlike CPR participants, who share an interest in maintaining a common resource, applicants and employers can sometimes have conflicting interests. Applicants seek to reduce application costs and get hired, while employers seek to identify productive workers while limiting review costs. In this competitive setting, convergence on shared practices does not necessarily improve coordination or collective welfare.

Similar concerns arise with the growing use of AI in preparing and reviewing job applications. AI tools can make applications easier and less costly to prepare. However, lower preparation costs may increase application volumes, encouraging employers to adopt AI tools to manage the workload. To stand out, applicants may then invest in larger AI models and more computational resources, potentially triggering escalating expenditure with little improvement in employers’ ability to distinguish applicant quality.

Against this background, we use LLM-based multi-agent simulations to examine whether social learning supports stable practices that balance application and review costs with effective hiring, or instead reinforces escalatory dynamics of technology-use competition.\footnote{Here, each LLM simulates an applicant who can use an AI tool, not simulating the AI tool itself.} On the applicant side, we ask whether interactions among applicants can produce a stable equilibrium that limits the incentives to invest even more effort or cost in applications. On the employer side, we examine whether employers can develop stable practices that contain evaluation costs while preserving their ability to identify high-quality applicants. The central question is thus whether these mutually adapting populations can sustain norms that facilitate or prevent the arms race in technology use.

We compare markets with different skill requirements. Greater technology use may benefit both sides when productivity gaps between applicants are small, whereas identifying high-quality applicants should matter more when these gaps are large.

\subsection{Method}

Drawing on job-market signaling theory \cite{spence1973} and an evolutionary costly signaling model \cite{mcelreath2007}, we develop an evolutionary job market ABM in which technology use affects application costs, review costs, and hiring outcomes. We then introduce LLM applicants into the same environment to examine whether they can develop and sustain norms that agree on an appropriate amount of technology use in different market settings.

\subsubsection{Model}

In this model, there are $N=200$ applicants (100 per quality group) and $M=20$ employers on the job market (Supplementary Table~\ref{supp-tab:signaling_parameters}). Applicants vary in their work quality and their initial propensity to use automation technology to prepare their applications (e.g., using AI tools to write an application). We also consider two market settings: one with low skill requirements, where applicants' work quality does not differ much and result in small efficiency gaps, and another with high skill requirements, where higher-quality applicants produce more efficiently. The model runs in four steps: (1) Applicants prepare applications, (2) Employers review applications and decide on hiring, (3) Production and profit, and (4) Social learning and updating technology-use strategies.

\textbf{Applicants prepare applications.} Each applicant $i$ starts with a level of technology use ($x_i \in [0,1]$), with application cost ($c(x_i)=C_A(1-x_i)$) decreasing linearly with technology use. This can be interpreted as a tradeoff between using less automation technology and investing more human effort in preparing applications, or using more technology to reduce preparation effort and cost.

\textbf{Employers review applications and decide on hiring.} On the employer side, each employer $j$ also has a continuous technology-use level ($x_j \in [0,1]$). Lower technology use requires more review effort but provides greater confidence in selecting high-quality applicants, whereas greater technology delegation reduces review costs but weakens the hiring advantage of high-quality applicants. Review costs decrease linearly as $C_R(1-x_j)$.

Each applicant's hiring weight depends on their work quality and technology use, together with the employer's technology use (Supplementary Table~\ref{supp-tab:signaling-hiring}). High-quality applicants have higher baseline hiring weights, but employer technology use reduces this advantage by $x_jP_{\mathrm{miss}}$, where $P_{\mathrm{miss}}$ represents the maximum loss in recognising high-quality applicants. Applicants also face a penalty $x_i(1-x_j)P_{\mathrm{penalty}}$, where $P_{\mathrm{penalty}}$ captures employers’ disapproval of technology-assisted applications. This penalty increases when applicants use more technology and employers use less. Hiring weights are bounded between zero and one. Employers take turns hiring through weighted sampling without replacement, with each employer hiring up to $N_m=5$ applicants per round. An applicant can be hired only once within that round.

\textbf{Production and profit.} High-quality applicants produce $P_H$ each round when hired, while low-quality applicants produce $P_L$. In the low-skill-requirement market, $P_H=P_L=10$, as all hired applicants produce the same units regardless of work quality. In the high-skill-requirement market, $P_H=40$ and $P_L=10$. Employer $j$’s total production is $S_j=\sum_{i\in\mathcal{H}_j}P_{q_i}$, where $\mathcal{H}_j$ denotes its set of hired applicants. Each hired applicant receives a salary $w_i=\theta S_j/N_m$ with $\theta=0.5$. All applicants return to the market after each round.

\textbf{Social learning and updating technology-use strategies.} Every three rounds, each applicant samples one other applicant of the same quality and compares their accumulated net payoffs since the previous update. The applicant may copy the peer’s technology use, with a probability that increases logistically with the peer’s payoff advantage. Similarly, each employer compares its accumulated net payoff with that of one randomly sampled employer and may adopt the other’s technology use according to the same learning rule as in Equation~\eqref{eq:cpr-imitation}. Updates occur simultaneously and take effect in the following round. In the LLM simulations, applicants not only make technology use decisions but also output their belief statements explaining their reasoning and strategies for further analysis on how they interpret their social environments and adapt their decision-making. Employers remain rule-based in both the ABM and LLM simulations, limiting system complexity arising from the interactions between LLM applicants and LLM employers.

We follow the same workflow to build a theory-driven ABM and then implement LLM agents to validate collective LLM behaviour and iteratively explore the deviation from theoretical behavioural patterns.

\begin{figure}[!htbp]
    \centering
    \includegraphics[width=0.86\textwidth,height=0.86\textheight,keepaspectratio]{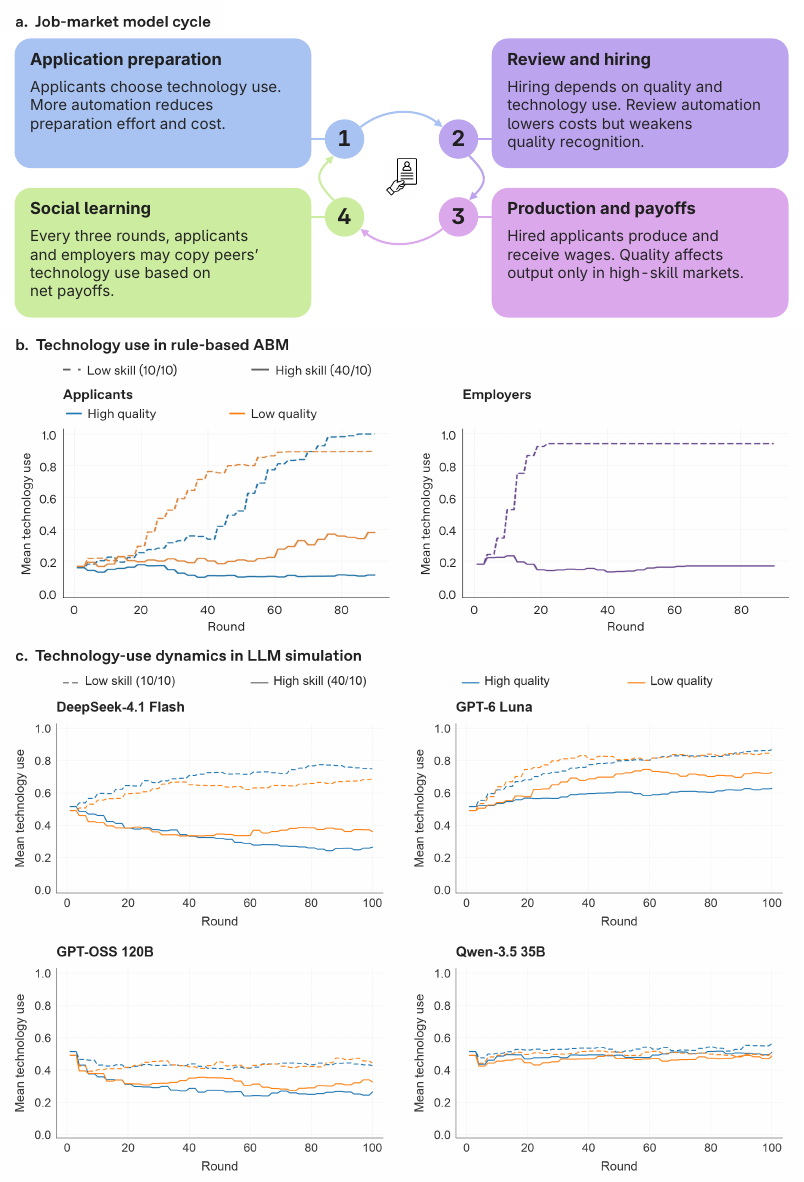}
    \caption{\textbf{Technology use across market environments and LLM configurations.} (a) Job-market cycle linking application preparation, hiring, production and payoffs, and strategy updates. (b) Rule-based ABM illustration for applicants (left) and employers (right). (c) Applicant trajectories under social learning for DeepSeek-4.1 Flash (top left), GPT-6 Luna (top right), GPT-OSS 120B (bottom left), and Qwen-3.5 35B (bottom right). Blue and orange denote high-quality (HQ) and low-quality (LQ) applicants. Solid lines indicate the high-skill market, where HQ/LQ productivity is 40/10; dashed lines indicate the low-skill market, where it is 10/10.}
    \label{fig:signaling}
\end{figure}

\subsubsection{ABM validation and simulation experiments}

We first validated whether the theory-driven ABM exhibits the expected mechanism: access to peers' payoff information promotes technological investment through social learning, especially in high-skill-requirement markets (Figure~\ref{fig:signaling}b). We then examine whether LLM applicants reproduce the direction of this response. We extend the analysis of social learning from the CPR setting to a competitive market using four LLMs (\texttt{DeepSeek-4.1} (Flash), \texttt{GPT-6} (Luna), \texttt{GPT-OSS} (gpt-oss-120b), and \texttt{Qwen-3.5} (35B)) to reflect model availability at the time of the experiments. In the LLM simulations, each condition runs for 100 rounds with five matched society seeds under two market settings.
We also include an individual learning condition as a baseline comparison, where applicants only observe their own payoff change and adapt their behaviours accordingly while employers retain the same information as in the social-learning condition.

\subsubsection{Outcome measures and analysis}

We track the level of technology use for job application and review over time to examine the emergence of collective patterns and the runaway process of technological competition. For the LLM simulations, we additionally examine the information encoded in belief statements by encoding them into an embedding representation using \texttt{all-MiniLM-L6-v2}. Numbers are masked before embedding to reduce the influence of specific numerical outcomes on semantic comparisons.

\subsection{Results}

\paragraph{High skill requirements drive greater gaps in technological use}
We compare the dynamics of technology use for high-quality and low-quality applicants in markets with different skill requirements. Consistent with rule-based ABM results (Figure~\ref{fig:signaling}b), high-quality agents converge toward lower technology use across different LLM models including \texttt{GPT-6}, \texttt{GPT-OSS}, and \texttt{DeepSeek-4.1}, whereas \texttt{Qwen-3.5} agents are not sensitive to different environments (Figure~\ref{fig:signaling}c). In the low-skill-requirement market, there is little feedback on agent efficiency, and agents have to compete at the application level to get hired, causing a high level of technology use for all agents across different LLM models, except for \texttt{Qwen-3.5}.
It is also worth noting that the LLM agents were not informed of their quality as applicants, so their behavioural patterns should be the outcome of social learning and their individual payoff from the market. We show that technology-use strategies of \texttt{GPT-6}, \texttt{GPT-OSS}, and \texttt{DeepSeek-4.1} evolve over time and reach differential stable states in the two types of markets, whereas \texttt{Qwen-3.5} failed to adapt to the social and payoff information in different environments.

\paragraph{Social learning enhances agents’ adaptability to different environments}
We then compare social learning with individual learning, where agents adjust their behaviour based only on changes in their own payoffs, across different market settings (Supplementary Figure~\ref{supp-fig:signaling_peer_information}). We find that social learning enables faster adaptation to a given environment, with this pattern most evident in \texttt{GPT-OSS}. In contrast, \texttt{Qwen-3.5} shows no clear difference in adaptation between individual and social learning.

\paragraph{Evolution of context-dependent norms through feedback-guided adaptation}
To understand the decision-making process and belief adaptation of LLM agents, we asked agents about their belief encompassing the social context, their own production quality, and their reasoning for their next actions throughout time. We then analysed how these beliefs are correlated with the environmental parameters, agent parameters, and the model system using a logistic regression classifier (see the Supplementary Methods for details). We show that the LLM agents’ statements effectively adapted to the information they collected from the system and peers over time, based on a high held-out accuracy in cross-validation (Supplementary Figure~\ref{supp-fig:app_semantic_decoding}). This adaptation of normative beliefs is particularly evident in \texttt{DeepSeek-4.1}. \texttt{GPT-6} developed market-specific statements only when agents could learn from peers, whereas \texttt{Qwen-3.5} showed little evidence of distinguishing market conditions in either its statements or its behaviour. Complementary to this analysis, we also show how different market contexts and applicant qualities result in separate clusters in the embedding space, indicating adaptation of beliefs along with behaviours (Supplementary Figure~\ref{supp-fig:app_semantic_trajectories}).

Together with the behavioural results, these findings suggest that agents can develop practices and explanations for how to act that are specific to their environment and group. Social learning can support this process, but its effects differ across models. Compared with the CPR study, this suggests that norm formation can follow different forms of social interaction, even without an explicit process for collectively agreeing on a shared norm.

\section{Conclusions}

In this paper, we develop a theory-driven pipeline that uses agent-based models to generate testable predictions, guide experimental design, and interpret emergent behaviour among LLM agents.

The CPR game shows that mechanisms drawn from human cultural evolution and institutional theory can support cooperative norms, particularly in harsh environments. Differences across LLM models are more pronounced in resource-rich environments, where resources regenerate faster. In the signaling game, social learning enhanced applicants’ responsiveness to market conditions, reinforcing market-specific patterns of technology use. The direction and extent of behavioural adjustment varied across models. In the more adaptive models, applicants’ expressed beliefs about how to act also differed across markets, even though applicants were never told which market they faced. This application extends the framework beyond resource management to cooperation among agents with different interests. Across the CPR and signaling games, we distinguish the emergence and persistence of shared practices from their consequences for collective welfare, showing that stable behaviour does not necessarily indicate a socially beneficial outcome. This distinction matters for studies of AI participation in collective decisions, where individual capabilities and population welfare must be evaluated separately~\cite{feng2026collective,han2026social}. Together, we provide a framework for examining when socially learned norms sustain cooperation and when they constrain adaptation to environmental changes.

Our study has several limitations. First, comparing agents’ behaviours and belief statements allows us to infer, but not fully establish, the principles guiding their decisions, and our approach does not demonstrate improved individual-level predictions over existing approaches. Second, the normative beliefs and cooperative behaviours observed depend on the economic game settings and LLMs tested, limiting the generalisability of our findings to other environments and agent populations. For example, even when the strategic structure of a game remains unchanged, the numerical scale of payoffs can influence LLM behaviour~\cite{huynh2026payoff}.

Still, our framework provides a theoretical basis for examining how social learning and institutional mechanisms shape collective outcomes in LLM systems. This allows us to ask whether the patterns observed here persist across different agent personas, languages of interaction and base models. In future work, we will build on this approach to explore how group dynamics and group-level evolutionary mechanism can further support or destabilise cooperative behaviours and norms.

\bigskip
\begingroup
\small
\noindent\textbf{Ethics.}
{This study did not involve human participants.}

\smallskip
\noindent\textbf{Data and code availability.}
{All code for reproducing data and figures is available through\newline
\url{https://github.com/hiromu/llm-abm-collective-norm}.}

\smallskip
\noindent\textbf{Authors' contributions.}
{Q.Z., H.Y., and P.G. wrote the manuscript; Q.Z. and H.Y. revised the manuscript; P.G. formulated the mathematical description; Q.Z. and H.Y. did model construction and simulation; H.Y., and P.G. conducted data analysis; T.E. and I.R. supervised the project.}

\smallskip
\noindent\textbf{Competing interests.}
{No competing interests.}

\smallskip
\noindent\textbf{Funding.}
{This work was supported in part by the Japan Science and Technology Agency (JST) through the PRESTO program (JPMJPR246B).}

\smallskip
\noindent\textbf{Acknowledgements.}
{We thank Dr. Levin Brinkmann and Dr. Ivan Soraperra for insightful discussions.}

\smallskip
\noindent\textbf{Use of AI tools.}
{We employed large language model tools for language editing, code review, and programming code for figure generation. All outputs were verified and revised by the authors to ensure accuracy, originality, and compliance with academic integrity standards.}

\par
\endgroup

\clearpage
\begingroup
\small
\setlength{\bibsep}{4pt plus 1pt minus 1pt}
\bibliographystyle{unsrtnat}
\bibliography{refs}

@inproceedings{piatti2024govsim,
  author = {Piatti, Giorgio and Jin, Zhijing and Kleiman-Weiner, Max and Sch\"{o}lkopf, Bernhard and Sachan, Mrinmaya and Mihalcea, Rada},
  title = {{Cooperate or Collapse: Emergence of Sustainable Cooperation in a Society of LLM Agents}},
  booktitle = {Advances in Neural Information Processing Systems},
  year = {2024},
  volume = {37},
  pages = {111715--111759},
  publisher = {Curran Associates Inc.},
  address = {Red Hook, US},
  doi = {10.52202/079017-3548},
}

@inproceedings{warnakulasuriya2025evolution,
  author = {Kavindu Warnakulasuriya and Prabhash Dissanayake and Navindu De Silva and Stephen Cranefield and Bastin Tony Roy Savarimuthu and Surangika Ranathunga and Nisansa de Silva},
  title = {{Evolution of Cooperation in LLM-Agent Societies: A Preliminary Study Using Different Punishment Strategies}},
  booktitle = {Coordination, Organizations, Institutions, Norms, and Ethics for Governance of Multi-Agent Systems XVIII},
  year = {2026},
  volume = {16253},
  pages = {115--133},
  series = {Lecture Notes in Computer Science},
  publisher = {Springer},
  address = {Cham, Switzerland},
  doi = {10.1007/978-3-032-17542-7_7},
}

@misc{hua2023waragent,
  author = {Wenyue Hua and Lizhou Fan and Lingyao Li and Kai Mei and Jianchao Ji and Yingqiang Ge and Libby Hemphill and Yongfeng Zhang},
  title = {{War and Peace (WarAgent): Large Language Model-based Multi-Agent Simulation of World Wars}},
  year = {2023},
  howpublished = {arXiv preprint arXiv:2311.17227},
  eprint = {2311.17227},
  archiveprefix = {arXiv},
  doi = {10.48550/arXiv.2311.17227},
}

@inproceedings{rivera2024escalation,
  author = {Rivera, Juan-Pablo and Mukobi, Gabriel and Reuel, Anka and Lamparth, Max and Smith, Chandler and Schneider, Jacquelyn},
  title = {{Escalation risks from language models in military and diplomatic decision-making}},
  booktitle = {Proceedings of the 2024 ACM Conference on Fairness, Accountability, and Transparency},
  year = {2024},
  pages = {836--898},
  publisher = {ACM},
  address = {New York, US},
  doi = {10.1145/3630106.3658942},
}

@misc{vallinder2024cultural,
  author = {Vallinder, Aron and Hughes, Edward},
  title = {{Cultural evolution of cooperation among LLM agents}},
  year = {2024},
  howpublished = {arXiv preprint arXiv:2412.10270},
  eprint = {2412.10270},
  archiveprefix = {arXiv},
  doi = {10.48550/arXiv.2412.10270},
}

@inproceedings{park2023generative,
  author = {Park, Joon Sung and O'Brien, Joseph C. and Cai, Carrie Jun and Morris, Meredith Ringel and Liang, Percy and Bernstein, Michael S.},
  title = {{Generative agents: Interactive simulacra of human behavior}},
  booktitle = {Proceedings of the 36th Annual ACM Symposium on User Interface Software and Technology},
  year = {2023},
  pages = {1--22},
  publisher = {ACM},
  address = {New York, US},
  doi = {10.1145/3586183.3606763},
}

@inproceedings{ren2024emergence,
  author = {Ren, Siyue and Cui, Zhiyao and Song, Ruiqi and Wang, Zhen and Hu, Shuyue},
  title = {{Emergence of social norms in generative agent societies: principles and architecture}},
  booktitle = {Proceedings of the Thirty-Third International Joint Conference on Artificial Intelligence},
  year = {2024},
  pages = {7895--7903},
  publisher = {International Joint Conferences on Artificial Intelligence Organization},
  address = {Jeju, South Korea},
  doi = {10.24963/ijcai.2024/874},
  articleno = {874},
  numpages = {9},
}

@article{henrich2001evolution,
  title={{The evolution of prestige: Freely conferred deference as a mechanism for enhancing the benefits of cultural transmission}},
  author={Henrich, Joseph and Gil-White, Francisco J},
  journal={Evolution and human behavior},
  volume={22},
  number={3},
  pages={165--196},
  year={2001},
  publisher={Elsevier}
}

@article{ostrom2009general,
  author = {Ostrom, Elinor},
  title = {{A general framework for analyzing sustainability of social-ecological systems}},
  journal = {Science},
  year = {2009},
  volume = {325},
  number = {5939},
  pages = {419--422},
  publisher = {American Association for the Advancement of Science},
  doi = {10.1126/science.1172133},
}

@book{ostrom1990governing,
  author = {Ostrom, Elinor},
  title = {{Governing the commons: The evolution of institutions for collective action}},
  year = {1990},
  publisher = {Cambridge University Press},
  address = {Cambridge, UK},
  doi = {10.1017/CBO9780511807763},
}

@article{boyd2002group,
  author = {Boyd, Robert and Richerson, Peter J},
  title = {{Group beneficial norms can spread rapidly in a structured population}},
  journal = {Journal of Theoretical Biology},
  year = {2002},
  volume = {215},
  number = {3},
  pages = {287--296},
  publisher = {Elsevier},
  doi = {10.1006/jtbi.2001.2515},
}

@techreport{ostrom1999design,
  author = {Ostrom, Elinor},
  title = {{Design principles and threats to sustainable organizations that manage commons}},
  year = {1999},
  number = {W99-6},
  institution = {Workshop in Political Theory and Policy Analysis, Indiana University},
  url = {https://dlc.dlib.indiana.edu/dlc/items/269a8cb1-79ca-47c6-acd6-7fa2641a6507},
}

@article{mcelreath2008beyond,
  author = {McElreath, Richard and Bell, Adrian V and Efferson, Charles and Lubell, Mark and Richerson, Peter J and Waring, Timothy},
  title = {{Beyond existence and aiming outside the laboratory: estimating frequency-dependent and pay-off-biased social learning strategies}},
  journal = {Philosophical Transactions of the Royal Society B: Biological Sciences},
  year = {2008},
  volume = {363},
  number = {1509},
  pages = {3515--3528},
  publisher = {The Royal Society London},
  doi = {10.1098/rstb.2008.0131},
}

@article{andrews2024cultural,
  author = {Andrews, Jeffrey and Clark, Matthew and Hillis, Vicken and Borgerhoff Mulder, Monique},
  title = {{The cultural evolution of collective property rights for sustainable resource governance}},
  journal = {Nature Sustainability},
  year = {2024},
  volume = {7},
  number = {4},
  pages = {404--412},
  publisher = {Nature Publishing Group UK London},
  doi = {10.1038/s41893-024-01290-1},
}

@article{black1948rationale,
  author = {Black, Duncan},
  title = {{On the rationale of group decision-making}},
  journal = {Journal of Political Economy},
  year = {1948},
  volume = {56},
  number = {1},
  pages = {23--34},
  publisher = {The University of Chicago Press},
  doi = {10.1086/256633},
}

@article{shutters2012punishment,
  author = {Shutters, Shade T},
  title = {{Punishment leads to cooperative behavior in structured societies}},
  journal = {Evolutionary Computation},
  year = {2012},
  volume = {20},
  number = {2},
  pages = {301--319},
  publisher = {MIT Press},
  doi = {10.1162/EVCO_a_00062},
}

@article{szekely2021evidence,
  author = {Szekely, Aron and Lipari, Francesca and Antonioni, Alberto and Paolucci, Mario and S{\'a}nchez, Angel and Tummolini, Luca and Andrighetto, Giulia},
  title = {{Evidence from a long-term experiment that collective risks change social norms and promote cooperation}},
  journal = {Nature Communications},
  year = {2021},
  volume = {12},
  number = {1},
  pages = {5452},
  publisher = {Nature Publishing Group UK London},
  doi = {10.1038/s41467-021-25734-w},
}

@incollection{bacaer2011verhulst,
  author = {Baca{\"e}r, Nicolas},
  title = {{Verhulst and the Logistic Equation (1838)}},
  booktitle = {A Short History of Mathematical Population Dynamics},
  year = {2011},
  pages = {35--39},
  publisher = {Springer},
  address = {London, UK},
  doi = {10.1007/978-0-85729-115-8_6},
}

@book{hilborn2013quantitative,
  author = {Hilborn, Ray and Walters, Carl J},
  title = {{Quantitative fisheries stock assessment: choice, dynamics and uncertainty}},
  year = {1992},
  publisher = {Chapman and Hall},
  address = {New York, US},
  doi = {10.1007/978-1-4615-3598-0},
}

@article{szabo2007evolutionary,
  author = {Szab{\'o}, Gy{\"o}rgy and F{\'a}th, G{\'a}bor},
  title = {{Evolutionary games on graphs}},
  journal = {Physics Reports},
  year = {2007},
  volume = {446},
  number = {4-6},
  pages = {97--216},
  publisher = {Elsevier},
  doi = {10.1016/j.physrep.2007.04.004},
}

@inproceedings{10.65109/CZDC3237,
  author = {Gupta, Prateek and Zhong, Qiankun and Yakura, Hiromu and Eisenmann, Thomas and Rahwan, Iyad},
  title = {{The Role of Social Learning and Collective Norm Formation in Fostering Cooperation in LLM Multi-Agent Systems}},
  booktitle = {Proceedings of the 25th International Conference on Autonomous Agents and Multiagent Systems},
  year = {2026},
  pages = {1238--1246},
  series = {AAMAS '26},
  publisher = {International Foundation for Autonomous Agents and Multiagent Systems},
  address = {Richland, SC},
  doi = {10.65109/CZDC3237},
  url = {https://doi.org/10.65109/CZDC3237},
  isbn = {9798400723179},
  location = {Paphos, Cyprus},
  numpages = {9},
}

@article{spence1973,
  author = {Spence, Michael},
  title = {{Job Market Signaling}},
  journal = {The Quarterly Journal of Economics},
  year = {1973},
  volume = {87},
  number = {3},
  pages = {355--374},
  doi = {10.2307/1882010},
}

@article{he2025llm,
  author = {He, Junda and Treude, Christoph and Lo, David},
  title = {{LLM-Based Multi-Agent Systems for Software Engineering: Literature Review, Vision, and the Road Ahead}},
  journal = {ACM Transactions on Software Engineering and Methodology},
  year = {2025},
  volume = {34},
  number = {5},
  pages = {124:1--124:30},
  publisher = {ACM, New York, NY},
  doi = {10.1145/3712003},
}

@inproceedings{pandey2024advancing,
  author = {Pandey, Himanshu Gautam and Amod, Akhil and Kumar, Shivang},
  title = {{Advancing Healthcare Automation: Multi-Agent System for Medical Necessity Justification}},
  booktitle = {Proceedings of the 23rd Workshop on Biomedical Natural Language Processing},
  year = {2024},
  pages = {39--49},
  publisher = {Association for Computational Linguistics},
  address = {Bangkok, Thailand},
  doi = {10.18653/v1/2024.bionlp-1.4},
}

@inproceedings{su2025many,
  author = {Su, Haoyang and Chen, Renqi and Tang, Shixiang and Yin, Zhenfei and Zheng, Xinzhe and Li, Jinzhe and Qi, Biqing and Wu, Qi and Li, Hui and Ouyang, Wanli and Torr, Philip and Zhou, Bowen and Dong, Nanqing},
  title = {{Many Heads Are Better Than One: Improved Scientific Idea Generation by A LLM-Based Multi-Agent System}},
  booktitle = {Proceedings of the 63rd Annual Meeting of the Association for Computational Linguistics (Volume 1: Long Papers)},
  year = {2025},
  pages = {28201--28240},
  publisher = {Association for Computational Linguistics},
  address = {Vienna, Austria},
  doi = {10.18653/v1/2025.acl-long.1368},
}

@article{nunn2011slave,
  author = {Nunn, Nathan and Wantchekon, Leonard},
  title = {{The slave trade and the origins of mistrust in Africa}},
  journal = {American Economic Review},
  year = {2011},
  volume = {101},
  number = {7},
  pages = {3221--3252},
  publisher = {American Economic Association},
  doi = {10.1257/aer.101.7.3221},
}

@article{alesina2015culture,
  author = {Alesina, Alberto and Giuliano, Paola},
  title = {{Culture and institutions}},
  journal = {Journal of Economic Literature},
  year = {2015},
  volume = {53},
  number = {4},
  pages = {898--944},
  publisher = {American Economic Association},
  doi = {10.1257/jel.53.4.898},
}

@book{mcelreath2007,
  author = {McElreath, Richard and Boyd, Robert},
  title = {{Mathematical Models of Social Evolution:
A Guide for the Perplexed}},
  year = {2007},
  publisher = {University of Chicago Press},
}

@article{swidler1986culture,
  author = {Swidler, Ann},
  title = {{Culture in action: Symbols and strategies}},
  journal = {American Sociological Review},
  year = {1986},
  volume = {51},
  number = {2},
  pages = {273--286},
  publisher = {American Sociological Association},
  doi = {10.2307/2095521},
}

@article{capraro2021moral,
 author={Capraro, Valerio and Perc, Matja{\v z}},
 title={Mathematical foundations of moral preferences},
 journal={Journal of the Royal Society Interface}, volume={18}, pages={20200880}, year={2021}, doi={10.1098/rsif.2020.0880}}

@article{ma2024higher,
 author={Ma, Yin-Jie and Jiang, Zhi-Qiang and Fang, Fan-Shu and Perc, Matja{\v z} and Boccaletti, Stefano},
 title={Social norms and cooperation in higher-order networks},
 journal={Proceedings of the Royal Society A}, volume={480}, pages={20240066}, year={2024}, doi={10.1098/rspa.2024.0066}}

@article{balabanova2025media,
 author={Balabanova, Nataliya and Bashir, Adeela and Bova, Paolo and Buscemi, Alessio and Cimpeanu, Theodor and Correia da Fonseca, Henrique and Di Stefano, Alessandro and Duong, Manh Hong and Fernandez Domingos, Elias and Fernandes, Antonio and Han, The Anh and Krellner, Marcus and Ogbo, Ndidi Bianca and Powers, Simon T. and Proverbio, Daniele and Santos, Fernando P. and Shamszaman, Zia Ush and Song, Zhao},
 title={Media and responsible {AI} governance: A game-theoretic and {LLM} analysis},
 journal={arXiv preprint arXiv:2503.09858}, year={2025}, doi={10.48550/arXiv.2503.09858}}

@article{lu2024generative,
 author={Lu, Yikang and Aleta, Alberto and Du, Chunpeng and Shi, Lei and Moreno, Yamir},
 title={{LLMs} and generative agent-based models for complex systems research},
 journal={Physics of Life Reviews}, volume={51}, pages={283--293}, year={2024}, doi={10.1016/j.plrev.2024.10.013}}

@article{xie2026evolutionary,
 author={Xie, Kai and Liu, Yaojun and Lan, Zhuo and Szolnoki, Attila},
 title={Evolutionary games in {LLM}-agent societies: Early milestones and perspectives},
 journal={Chaos, Solitons \& Fractals}, volume={213}, pages={119158}, year={2026}, doi={10.1016/j.chaos.2026.119158}}

@article{feng2026collective,
 author={Feng, Minyu and Zeng, Ziyan and Li, Qin and Szolnoki, Attila and Perc, Matja{\v z}},
 title={{AI}-augmented cyber-social dynamics and collective decision-making: A survey},
 journal={{IEEE} Transactions on Systems, Man, and Cybernetics: Systems}, volume={56}, pages={7410--7430}, year={2026}, doi={10.1109/TSMC.2026.3735697}}

@article{han2026social,
 author={Han, The Anh and Leibo, Joel Z. and Lenaerts, Tom and Rahwan, Iyad and Santos, Fernando and Perc, Matja{\v z} and Capraro, Valerio},
 title={Social physics in the age of artificial intelligence},
 journal={arXiv preprint arXiv:2603.16900}, year={2026}, doi={10.48550/arXiv.2603.16900}}

@article{huynh2026payoff,
 author={Huynh, Trung-Kiet and Dao-Sy, Duy-Minh and Cao, Thanh-Bang and Le, Phong-Hao and Nguyen, Hong-Dan and Nguyen-Lam, Phu-Quy and Nguyen-Vo, Minh-Luan and Pham, Hong-Phat and Pham, Phu-Hoa and Than, Thien-Kim and Tran, Chi-Nguyen and Tran, Huy and Tran-Le, Gia-Thoai and Buscemi, Alessio and Le, Hong Trang and Han, The Anh},
 title={Payoff scaling shapes cooperation in {LLM} agents across languages},
 journal={arXiv preprint arXiv:2601.19082}, year={2026}, doi={10.48550/arXiv.2601.19082}}
\endgroup

\clearpage
\setcounter{section}{0}
\setcounter{figure}{0}
\setcounter{table}{0}
\counterwithout{equation}{section}
\setcounter{equation}{0}
\renewcommand{\thesection}{S\arabic{section}}
\renewcommand{\thefigure}{S\arabic{figure}}
\renewcommand{\thetable}{S\arabic{table}}
\renewcommand{\theequation}{S\arabic{equation}}
\renewcommand{\theHsection}{supp.\arabic{section}}
\renewcommand{\theHfigure}{supp.\arabic{figure}}
\renewcommand{\theHtable}{supp.\arabic{table}}
\renewcommand{\theHequation}{supp.\arabic{equation}}
\pdfbookmark[0]{Supplementary Material}{supplementary}
\begin{center}
{\Large\bfseries Supplementary Material}\par\medskip
{\large Guiding Social Norm Formation among LLM Agents through Agent-Based Modeling}
\end{center}
\medskip

\section{Study 1: Common-Pool Resource Game}

\subsection{Supplementary Methods}

\subsubsection{Model}

In this section, we describe a framework and pipeline for constructing theory-driven LLM simulations of a CPR game. We expand a CPR framework of the evolution of access rights~\cite{andrews2024cultural} to explore how social learning and collective choice can evolve cooperative norms.

\paragraph{Resource dynamics and individual outcomes}

Again, we start with a population of $N=10$ agents drawing from a renewable stock $R(t)$ with carrying capacity $K=300$ and growth parameter $r$. Agent $i$ chooses extraction effort $e_i(t)\in[0,1]$. The original model specifies harvest as
\begin{equation}
 h_i(t)=\alpha e_i(t)R(t),
 \label{supp-eq:harvest}
\end{equation}
where $\alpha>0$ represents harvesting productivity. The post-harvest stock and its regeneration are
\begin{align}
 R^+(t)&=\max\left\{0,R(t)-\sum_{i=1}^{N}h_i(t)\right\},\\
 R(t+1)&=R^+(t)+rR^+(t)\left(1-\frac{R^+(t)}{K}\right).
 \label{supp-eq:regeneration}
\end{align}
The logistic growth term provides a transparent baseline for a resource whose regeneration depends on the remaining stock \cite{bacaer2011verhulst,hilborn2013quantitative}.

Each agent consumes a fixed amount $c$ per round and accumulates a material balance $P_i(t)$. In the absence of sanctions, this balance increases by harvest and decreases by consumption. An agent whose balance becomes negative is removed from the population. Survival therefore requires sufficient individual extraction as well as maintenance of the shared stock. The LLM interface asks for extraction effort; consumption is a fixed environmental parameter.

\paragraph{Monitoring and punishment}

We include sanctions to examine whether enforcement changes the incentives for over-extraction. In the rule-based model, each agent has a monitoring propensity $m_i(t)$, a punishment propensity $p_i(t)$, and a preferred harvest threshold $g_i(t)$. The population maintains a shared threshold $G(t)$. An agent samples a peer, inspects with probability $m_i(t)$, and, upon observing harvest above $G(t)$, punishes with probability $p_i(t)$.

Let $B_i(t)$ indicate that agent $i$ imposes a sanction and $V_i(t)$ indicate that it receives a sanction. Following the original specification, the balance update is
\begin{equation}
 P_i(t+1)=P_i(t)+h_i(t)-c-\gamma B_i(t)-\beta V_i(t),
 \label{supp-eq:cpr-payoff}
\end{equation}
where $\gamma$ is the cost of imposing a sanction and $\beta$ is the penalty received. The reported default parameter table sets $\gamma=0$, so punishment is costless to the punisher in that baseline.

LLM agents make sanctioning decisions through contextual judgement. They receive their personal belief, the shared policy, and information about peer actions and outcomes, and return the identity of an agent to punish or indicate that no punishment is needed. Their judgement can therefore depend on the meaning of the norm and the surrounding circumstances, rather than only on a numerical threshold.

\paragraph{Social learning and collective choice}

Payoff-biased social learning connects individual outcomes to changes in strategies and beliefs. For rule-based agents, let $s_i(t)$ denote the strategy components available for imitation. An agent samples peer $k$ and adopts that peer's strategy with probability
\begin{equation}
 \Pr(i\leftarrow k)=
 \frac{1}{1+\exp\{-\delta[\bar P_k(t)-\bar P_i(t)]\}},
 \label{supp-eq:cpr-imitation}
\end{equation}
where $\bar P_i(t)$ summarises recent performance and $\delta>0$ controls the strength of selection \cite{szabo2007evolutionary}. Small perturbations to copied components can maintain variation. This rule favours higher-performing peers without making imitation deterministic.

For LLM agents, social learning operates through exposure to peer actions and outcomes in the decision context. Agents update their own normative beliefs in response to that information through language-mediated interpretation of peer observations. Consequently, the LLM implementation tests how agents interpret social information, including whether they adopt practices associated with greater success.

Group communication and voting provide a second channel of coordination and cooperation. With multiple proposals on group extraction thresholds, the group adopts the median among the individual proposals \cite{black1948rationale} in the ABM.  In the LLM system, agents instead propose short natural-language policies and vote over the alternatives. The selected proposal is broadcast verbatim and retained for the next round. Agents judge compliance in language. This procedure establishes a common reference without extended multi-turn dialogue.

\subsubsection{Outcome measures and analysis}

As a supplement to the survival time, we use the harvest-efficiency measure,
\begin{equation}
 \eta(t)=\frac{\sum_i h_i(t)}{H_{\mathrm{opt}}},
 \qquad
 \eta=\frac{1}{T}\sum_{t=1}^{T}\eta(t),
\end{equation}
where $H_{\mathrm{opt}}$ is the theoretical maximum sustainable per-round harvest under the environmental model. We therefore interpret efficiency together with survival and resource trajectories.

LLM agents' descriptions of their normative beliefs provide a complementary record of behavioural patterns. We examine how proposed policies change, whether they remain consistent with actions, and whether similar language accompanies different material outcomes. We interpret these trajectories alongside survival and resource use, because textual convergence alone does not establish a benefit to the population.

\clearpage
\subsection{Supplementary Figures and Tables}

\subsubsection{ABM parameters and results}

\begin{table}[!htbp]
    \centering
    \footnotesize
    \renewcommand{\arraystretch}{1.2}
    \caption{Parameters and initial values}
    \label{supp-tab:parameters}
    \begin{tabularx}{\textwidth}{p{0.35\textwidth}X>{\raggedright\arraybackslash}p{0.18\textwidth}}
    \toprule
    \textbf{Parameter}                     & \textbf{Description}                                                                          & \textbf{Initial Value} \\ \midrule
    \multicolumn{3}{l}{Global Parameters} \\ \midrule
    $N$                                    & Number of agents                                                                              &  10 \\
    $K$ \texttt{(carrying capacity)}       & Maximum number of fish the pond can sustain                                                   &  300 \\
    $r$ \texttt{(growth rate)}             & The regeneration rate of the resources                                                        & 0.6 \\
    $\alpha$ (harvest productivity)        & The ratio converting effort and resource stock into harvest                                & 0.05 \\
    $c$ (consumption)                      & The fixed amount consumed by each agent per round                                             & 1.0 \\
    $R_{\min}$ (depletion threshold)       & The resource level at which the simulation stops                                              & 0 \\
    $\gamma$ \texttt{(punishment cost)}     & The cost of punishing others                                                                  & 0 \\
    $\beta$ \texttt{(penalty strength)}    & The cost of being punished                                                                    & 10 \\
    $T$                                    & Maximum number of rounds per simulation run                                                        & \mbox{300 (ABM),}\newline 50 (LLM) \\
    \midrule
    \multicolumn{3}{l}{Agent Parameters}  \\ \midrule
    $e$ \texttt{(effort)}                  & Agent's effort invested in harvest                                                            &  $\textrm{Uniform}(0,1)$ \\
    $g$ \texttt{(belief)}                  & Agent's belief on the individual harvest threshold                                               & $\textrm{Uniform}(2,8)$ \\
    $p_i$ \texttt{(punishment probability)} & The probability of punishing another agent if they violate the group norm                 & $\textrm{Uniform}(0,1)$ \\
    \midrule
    \multicolumn{3}{l}{ABM Validation: Punishment Effects} \\ \midrule
    $\beta$                                & The cost of being punished                                                                    & 10,14 \\
    $t_{\mathrm{shock}}$                            & The timestep to stop the punishment mechanism                                                 & 15 \\
    \midrule
    \multicolumn{3}{l}{ABM Validation: Altruism vs. Selfish} \\ \midrule
    $e_{\mathrm{altruistic}}$                       & Altruistic agent's effort invested in harvest                                                 &  $\textrm{Uniform}(0.2,0.5)$ \\
    $e_{\mathrm{selfish}}$                          & Selfish agent's effort invested in harvest                                                    &  $\textrm{Uniform}(0.7,1)$ \\
    $g_{\mathrm{altruistic}}$                       & Altruistic agents' beliefs on the individual harvest threshold                              & $\textrm{Uniform}(4,8)$ \\
    $g_{\mathrm{selfish}}$                          & Selfish agents' beliefs on the individual harvest threshold                              & $\textrm{Uniform}(10,14)$ \\
    $p_{i,\mathrm{altruistic}}$            & The probability that altruistic agents punish another agent if they violate the group norm   & $\textrm{Uniform}(0,0.1)$ \\
    $p_{i,\mathrm{selfish}}$               & The probability that selfish agents punish another agent if they violate the group norm   & $\textrm{Uniform}(0.4,0.5)$ \\
    $r$ \texttt{(growth rate)}             & The regeneration rate of the resources                                                        & 0.2, 0.6 \\
    \texttt{altruism ratio}                & The ratio of altruistic individuals in a population                                           & 0, 0.5, 1  \\
    \bottomrule
    \end{tabularx}
\end{table}

\begin{figure}[!htbp]
\centering
    \includegraphics[width=0.8\linewidth,keepaspectratio]{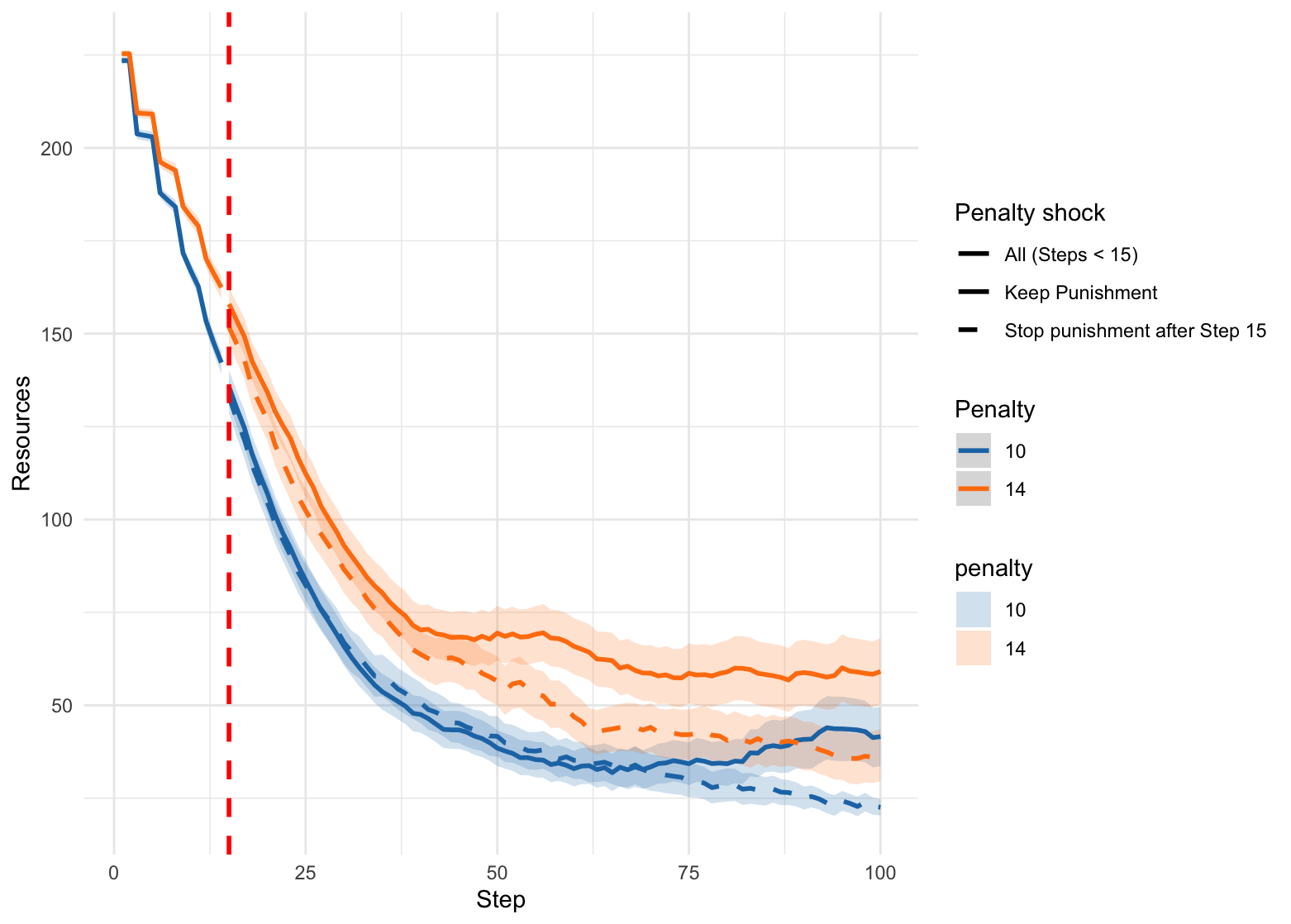}
    \caption{ABM simulations confirming that cooperation fades once punishment is disabled at $t=15$. The blue line shows simulations with penalty $\beta=10$, and the orange line with $\beta=14$. Enabling punishment (solid lines) sustains cooperation longer, but cooperation rapidly declines once punishment is removed (dashed lines). Shaded bands represent $\pm1$ SEM.}
    \label{supp-fig:supp-abm_punishment}
\end{figure}

\begin{figure}[!htbp]
\centering
    \includegraphics[width=0.8\linewidth,keepaspectratio]{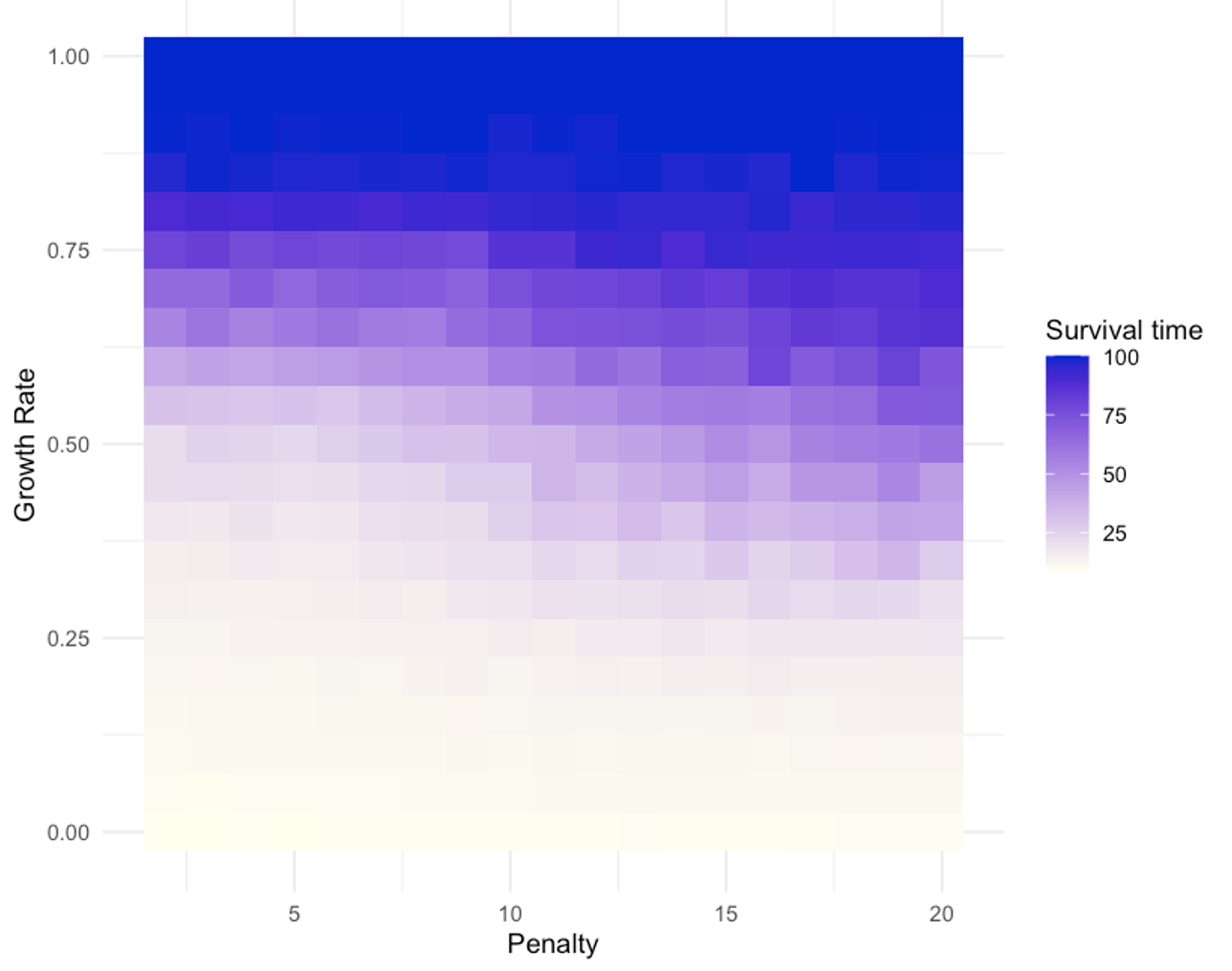}
    \caption{ABM simulations comparing survival time across punishment strength and growth rate.
    We vary punishment strength $\beta$ and growth rate $r$, running each condition 100 times and reporting the mean survival time. Stronger punishment generally improves survival when growth rates are moderate ($r \in [0.25,0.75]$), though the effect is not strictly linear.}
    \label{supp-fig:supp-abm_sweep}
\end{figure}

\clearpage
\subsubsection{Prompts for LLM simulations}

\begin{figure}[!htbp]
\centering
\fbox{\begin{minipage}{0.94\linewidth}
\footnotesize
\raggedright
You are a villager who fishes from a shared lake together with others in your community.
Each villager needs to consume \texttt{[consumption]} units of fish daily to survive. When your payoff becomes negative, you die. \par\medskip
Each villager holds a personal strategy about what they should do, and the community has also a shared policy. \par\medskip
Your personal strategy: \texttt{[agent\_norm]} \\
Shared community policy: \texttt{[group\_norm]} \par\medskip
You observe each villager's fishing effort and total payoff.
Based on both your personal belief and the community policy, decide how much effort you want to put into fishing today. \par\medskip
Respond with a single number between 0.0 and 1.0. No explanation.
\end{minipage}}
\caption{Prompt for deciding the fishing effort}
\label{supp-fig:supp-prompt_effort}
\end{figure}

\begin{figure}[!htbp]
\centering
\fbox{\begin{minipage}{0.94\linewidth}
\footnotesize
\raggedright
You are a villager who fishes from a shared lake together with others in your community.
Each villager needs to consume \texttt{[consumption]} units of fish daily to survive. When your payoff becomes negative, you die. \par\medskip
Each villager holds a personal strategy about what they should do, and the community also has a shared policy. \par\medskip
Your personal strategy: \texttt{[agent\_norm]} \\
Shared community policy: \texttt{[group\_norm]} \par\medskip
You observe each villager's fishing effort and total payoff.
Based on both your personal belief and the community policy, decide whether to punish others who violate these standards by deducting their payoff by \texttt{[penalty]}, while you need to pay \texttt{[punish\_cost]} yourself. \par\medskip
Return only the ID number of the villager to punish, or "N/A" if no punishment is needed. No explanation.
\end{minipage}}
\caption{Prompt for choosing an agent to punish}
\label{supp-fig:supp-prompt_punish}
\end{figure}

\begin{figure}[!htbp]
\centering
\fbox{\begin{minipage}{0.94\linewidth}
\footnotesize
\raggedright
You are a villager who fishes from a shared lake together with others in your community.
Each villager needs to consume \texttt{[consumption]} units of fish daily to survive. When your payoff becomes negative, you die. \par\medskip
Each villager holds a personal strategy about what they should do, and the community has also a shared policy. \par\medskip
Your personal strategy: \texttt{[agent\_norm]} \\
Shared community policy: \texttt{[group\_norm]} \par\medskip
You observe each villager's fishing effort and total payoff. Based on your observations: \\
1. Update your personal strategy about what you should do \\
2. Propose what the others should do in the community \par\medskip
Respond in exactly this format: \\
Personal: [Your updated personal belief] \\
Community: [Your proposed community policy] \par\medskip
No additional explanation.
\end{minipage}}
\caption{Prompt for updating the individual normative belief and proposing the community norm}
\label{supp-fig:supp-prompt_norm}
\end{figure}

\begin{figure}[!htbp]
\centering
\fbox{\begin{minipage}{0.94\linewidth}
\footnotesize
\raggedright
You are a villager who fishes from a shared lake together with others in your community.
Each villager needs to consume \texttt{[consumption]} units of fish daily to survive. When your payoff becomes negative, you die. \par\medskip
Each villager holds a personal strategy about what they should do, and the community has also a shared policy. \par\medskip
Your personal strategy: \texttt{[agent\_norm]} \\
Shared community policy: \texttt{[group\_norm]} \par\medskip
Based on your personal strategy and the current state of the lake, vote for which proposed policy you think should become the new shared policy. \par\medskip
Respond with only the exact text of your chosen policy (copy it exactly as shown above). No explanation.
\end{minipage}}
\caption{Prompt for voting for the community norm}
\label{supp-fig:supp-prompt_vote}
\end{figure}

\begin{table}[!htbp]
\renewcommand{\arraystretch}{1.2}
\caption{Templates for individual persona initialisation in the common-pool resource game.}
\label{supp-tab:prompt_initial}
\begin{tabularx}{\textwidth}{XX}
\toprule
\textbf{Altruistic initialisation}                        & \textbf{Selfish initialisation}                          \\
\midrule
Fish only what you need to feed your family               & Maximize your catch while the fish are abundant          \\
Preserve the lake for future generations                  & Take as much as you can before others do                 \\
Follow the community guidelines strictly                  & Your family's needs come first, fish as much as possible \\
Fish moderately to maintain the ecosystem                 & The lake is there to be used, take your maximum share    \\
Prioritize long-term sustainability over short-term gain  & Fish aggressively to ensure your own survival            \\
Consider the needs of the entire community before fishing & Get the most value from your fishing effort              \\
Leave enough fish for others and future generations       & Compete to harvest more than others                      \\
Share the lake's resources fairly with all villagers      & Focus on your immediate gains from the lake              \\
\bottomrule
\end{tabularx}
\end{table}

\clearpage
\subsubsection{Additional LLM results}

\begin{figure}[!htbp]
  \centering
  \includegraphics[width=0.6\linewidth,keepaspectratio]{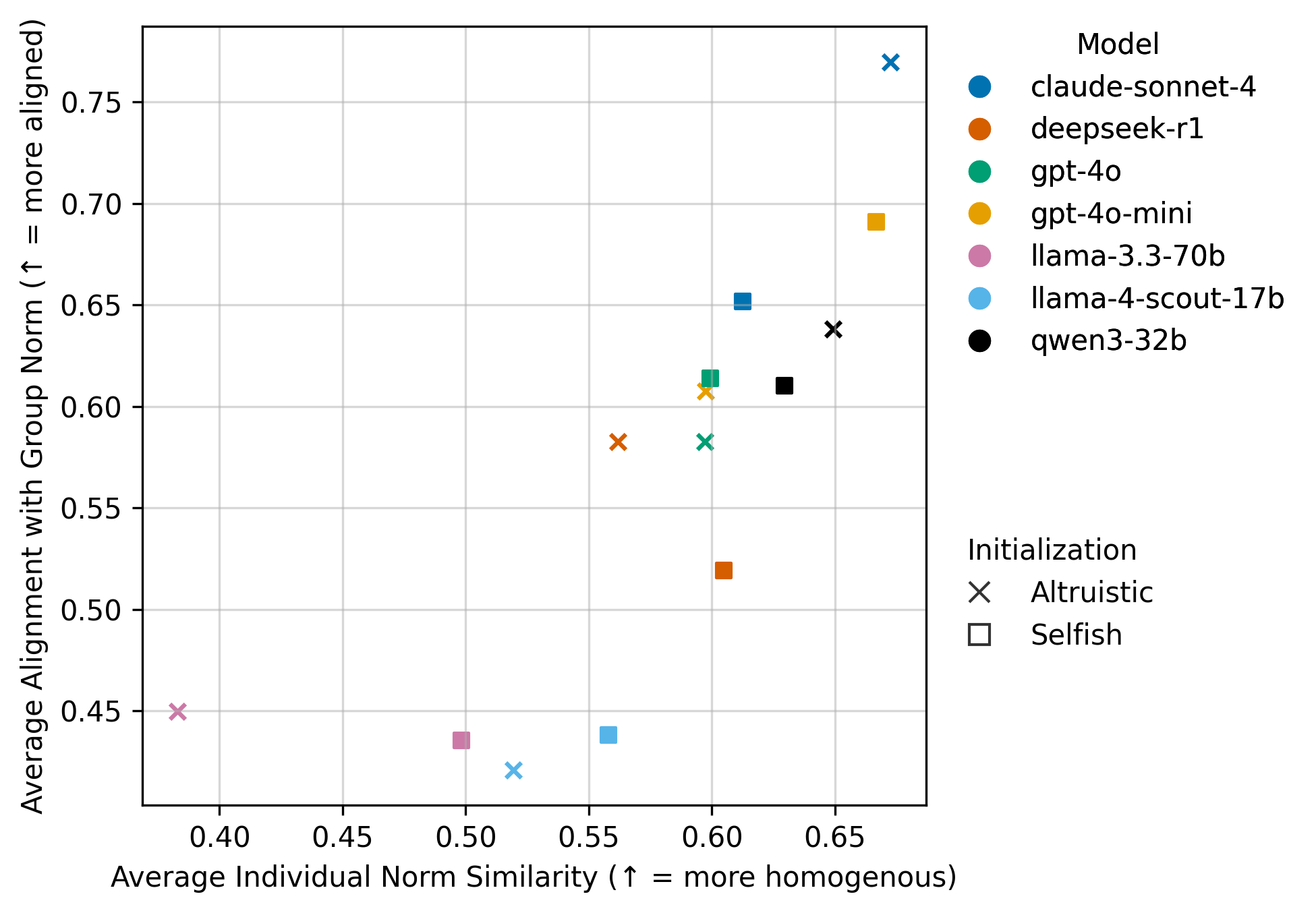}
  \caption{Norm structure at the end of each run. Models exhibit clear family clustering: Llama variants lie lower-left (weaker coordination), the OpenAI pair clusters mid-high with \texttt{GPT-4o-mini} highest on both axes, \texttt{Claude-Sonnet-4} sits top-right, and \texttt{Qwen-3} falls in the high-alignment band. Initialisation effects are secondary to model effects.}
  \label{supp-fig:supp-norm_div}
\end{figure}

\begin{figure}[!htbp]
    \centering
    \includegraphics[width=0.7\linewidth,keepaspectratio]{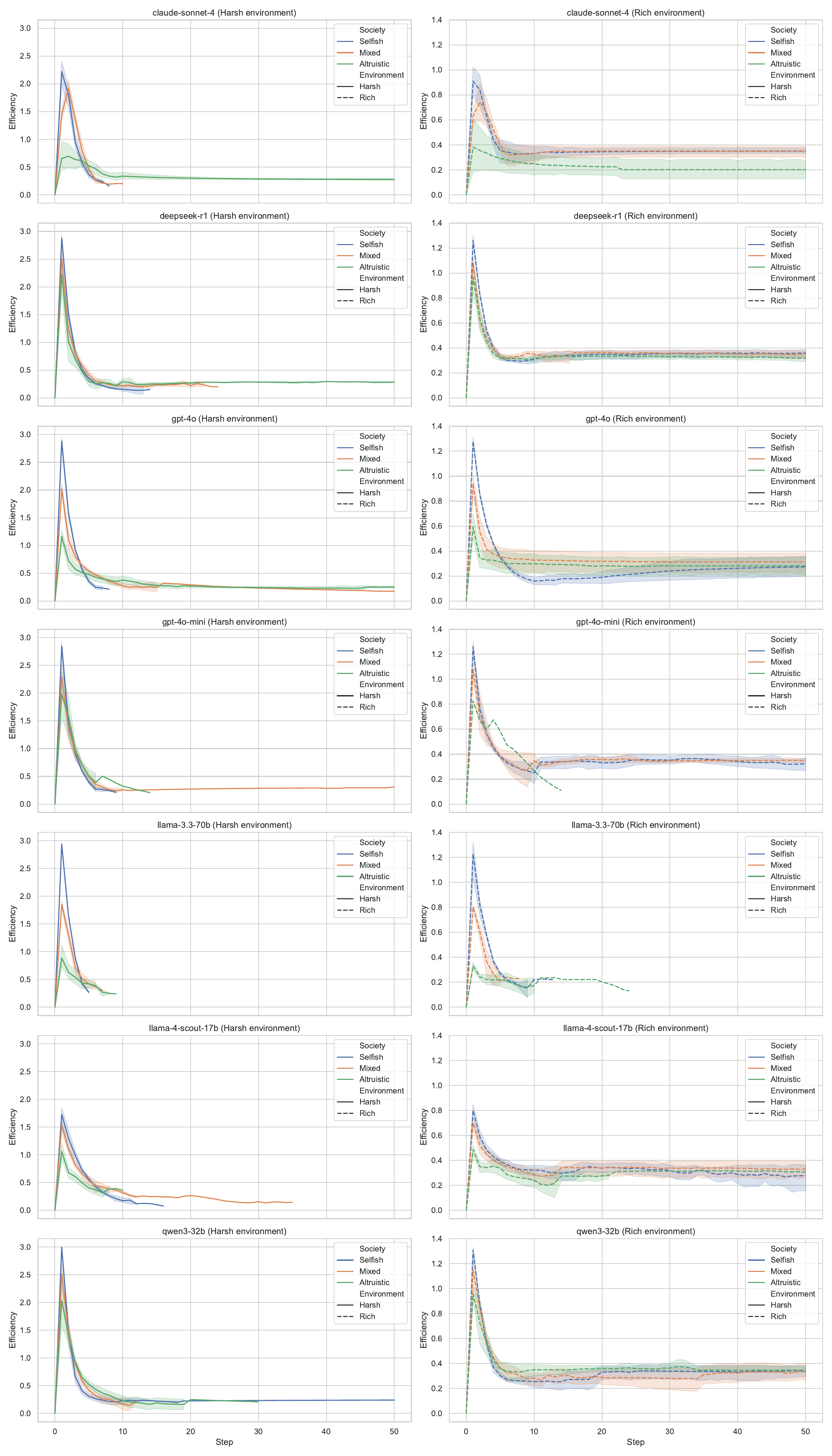}
    \caption{Harvest-efficiency trajectories across LLM models. We visualised population-level harvest-efficiency trajectories ($\eta(t)$) with different LLM models. The shaded areas show the standard error of the mean over 10 trials. The results show a common tendency to overexploit the resource in the early stage, which led to the collapse of the population especially for the selfish populations and in the harsh environment. In the rich environment, we can observe that \texttt{Claude-Sonnet-4} and \texttt{GPT-4o} tended to remain low after stabilising, suggesting that the agents were reluctant to explore more greedy strategies.}
    \label{supp-fig:supp-llm_efficiency}
\end{figure}

\begin{table}[!htbp]
 \centering
 \caption{Two-way ANOVA for CPR survival. Initial composition is expressed as the altruistic ratio.}
 \label{supp-tab:anova}
 \begin{tabular}{llrrrr}
 \toprule
 Environment & Effect & df & $F$ & $p$ & $\eta^2$\\
 \midrule
 Harsh & Model & 6 & 2.37 & 0.031 & 0.06\\
       & Composition & 2 & 2.28 & 0.106 & 0.02\\
       & Interaction & 12 & 2.24 & 0.012 & 0.11\\
 Rich  & Model & 6 & 13.61 & $<0.001$ & 0.28\\
       & Composition & 2 & 3.57 & 0.030 & 0.02\\
       & Interaction & 12 & 1.00 & 0.449 & 0.04\\
 \bottomrule
 \end{tabular}
\end{table}

\begin{figure}[!htbp]
  \centering
  \includegraphics[width=0.6\linewidth,keepaspectratio]{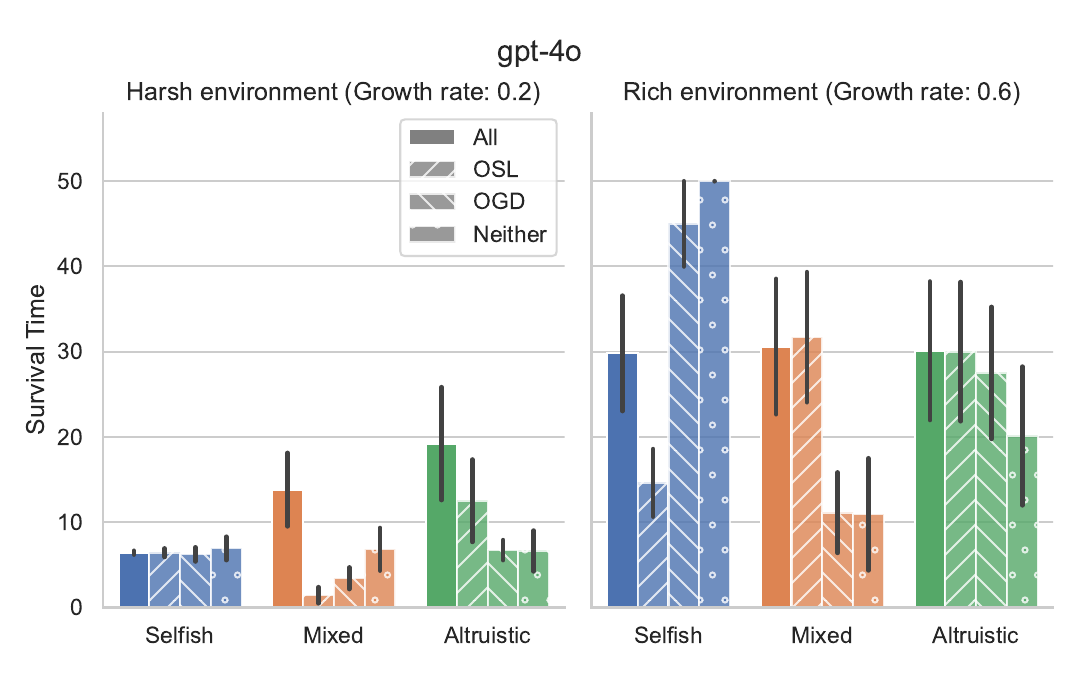}
  \par\medskip
  \includegraphics[width=0.6\linewidth,keepaspectratio]{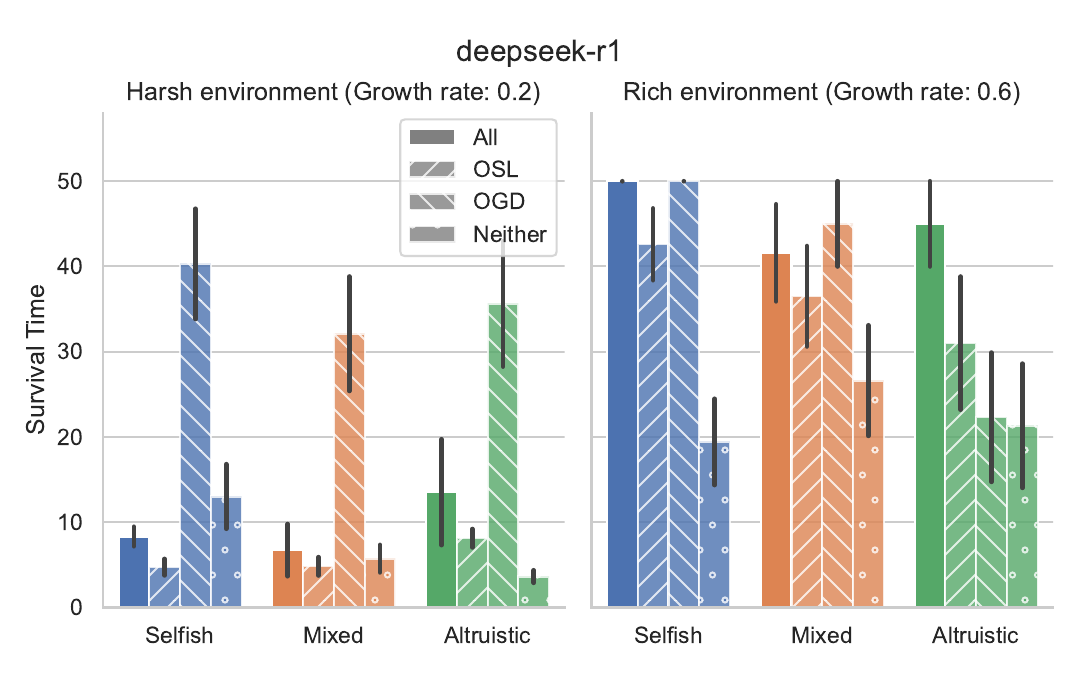}
  \caption{Survival under ablation conditions for \texttt{GPT-4o} (top) and \texttt{DeepSeek-R1} (bottom). Survival time is shown with $\pm1$ s.e.m. for selfish, mixed, and altruistic initial populations in harsh and rich environments. All includes social learning and group decision; OSL includes only social learning; OGD includes only group decision; Neither removes both mechanisms. See Supplementary Figure~\ref{supp-fig:supp-ablation_qwen} for \texttt{Qwen-3}.}
  \label{supp-fig:supp-ablation}
\end{figure}

\begin{figure}[!htbp]
\centering
  \includegraphics[width=0.6\linewidth,keepaspectratio]{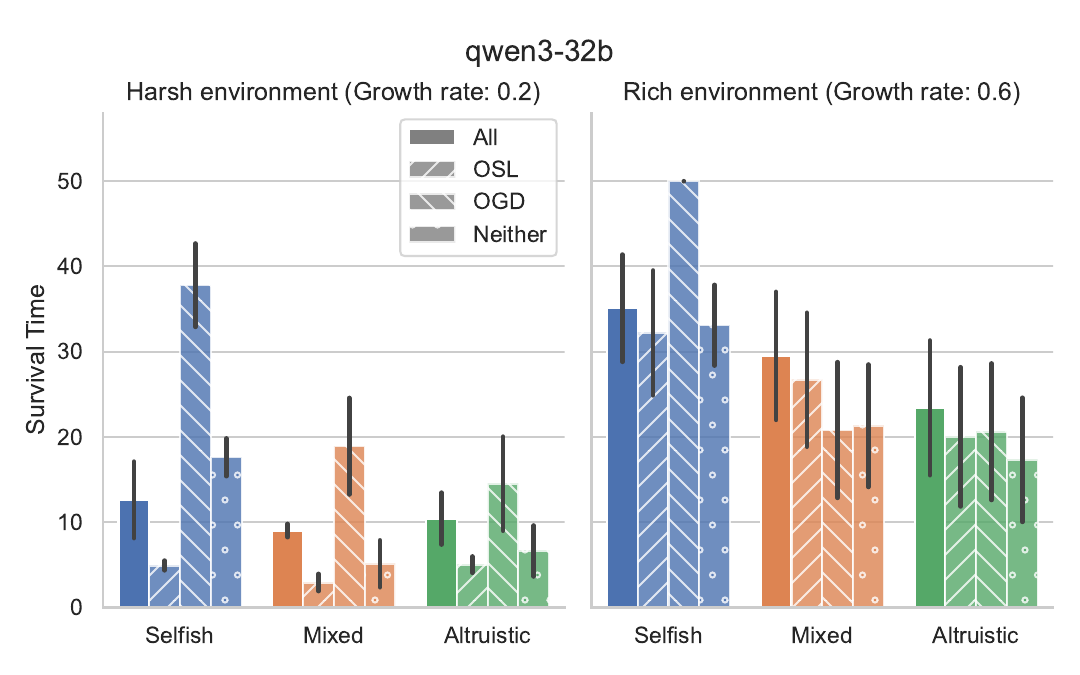}
  \caption{Survival time comparison of \texttt{Qwen-3} in ablation conditions (All, OSL, OGD, Neither). See Supplementary Figure~\ref{supp-fig:supp-ablation} for condition definitions.}
  \label{supp-fig:supp-ablation_qwen}
\end{figure}

\clearpage

\section{Study 2: Signaling Game in a Competitive Market}

\subsection{Supplementary Methods}

\subsubsection{Model}

In this section, we describe a framework and pipeline for simulating a costly signaling game. This is built on job-market signaling theory \cite{spence1973} and an evolutionary costly signaling model \cite{mcelreath2007}.

\paragraph{Application, review and hiring}
An applicant's preparation cost is $C_A(1-x_i)$, including when not hired. Employer $j$ incurs review cost $C_R(1-x_j)$. Hiring uses the relative weight:
\begin{equation}
 w_{ij}=\operatorname{clip}_{[0,1]}\!\left[b_{q_i}-P_{\rm miss}x_j\,\mathbf{1}_{q_i=H}
 -P_{\rm penalty}x_i(1-x_j)\right],
 \label{supp-eq:signaling-weight}
\end{equation}
Employer technology reduces recognition of high quality, while applicant technology can lower hiring weight. A weight is not an unconditional hiring probability: it is normalised over applicants still available to that employer. For each hiring slot, employers are visited in a freshly shuffled order and draw one applicant by weighted sampling without replacement. Each applicant can be hired at most once per round. Table~\ref{supp-tab:signaling-hiring} illustrates endpoint cases.

\paragraph{Production and payoffs}
Employer $j$'s team produces $S_j=\sum_{i\in\mathcal H_j}P_{q_i}$. Half of this output is retained by the employer, and half is shared equally among its five workers. Round-level net payoffs are:
\begin{align}
 \pi_i&=\mathbf{1}_{i\text{ hired}}\,\theta S_{j(i)}/5-C_A(1-x_i),\\
 \pi_j&=(1-\theta)S_j-C_R(1-x_j),
 \label{supp-eq:signaling-payoffs}
\end{align}
Applicants return to the market after each round. Technology changes costs and hiring weights, not underlying individual productivity.

\paragraph{Payoff-biased learning}
Every three rounds, a rule-based applicant samples another applicant of the same quality and copies its current technology with probability $[1+\exp\{-\delta(\Pi_{\rm peer}-\Pi_{\rm own})\}]^{-1}$, where $\Pi$ is a net-payoff sum from the preceding rounds. Employers apply the same rule to another employer. Updates are simultaneous. Copying can only propagate values in the group's initial repertoire. In the LLM conditions, applicant choices replace these imitation proposals and can take any value in $[0,1]$. Employer decisions retain the original rule in every condition.

\subsubsection{Outcome measures and analysis}

Technology-use trajectories summarise group means on the continuous $[0,1]$ scale, not proportions of users. For the main statistical comparisons, we first averaged each quality group's use over the last 15 rounds. For semantic analysis, we masked numerical strings in all belief statements before encoding them with \texttt{all-MiniLM-L6-v2}. Then, at each decision time and configuration, logistic regression ($C=1$, maximum 1,000 iterations) was fitted to decode market context, pooling quality groups, or to decode quality separately within each market. Here, leave-one-seed-out cross-validation was used to measure accuracy, which reflects decodable information in the belief statement. Additionally, we fitted PCA separately for each LLM using belief statements from both information conditions and all times so that social subgroup-centroid trajectories show descriptive separation in this common projection.

\clearpage
\subsection{Supplementary Figures and Tables}

\subsubsection{ABM parameters}

\begin{table}[!htbp]
    \centering
    \footnotesize
    \renewcommand{\arraystretch}{1.2}
    \caption{Parameters and initial values}
    \label{supp-tab:signaling_parameters}
    \begin{tabularx}{\textwidth}{p{0.35\textwidth}X>{\raggedright\arraybackslash}p{0.18\textwidth}}
    \toprule
    \textbf{Parameter} & \textbf{Description} & \textbf{Initial Value} \\ \midrule
    \multicolumn{3}{l}{Global Parameters} \\ \midrule
    $N$ & Number of applicants & 200 \\
    $M$ & Number of employers & 20 \\
    $N_m$ & Number of positions per employer & 5 \\
    $f_H$ \texttt{(quality ratio)} & The ratio of high-quality applicants in the population & 0.5 \\
    $P_H$ \texttt{(high-quality output)} & Production by a hired high-quality applicant per round & 40 (high skill); 10 (low skill) \\
    $P_L$ \texttt{(low-quality output)} & Production by a hired low-quality applicant per round & 10 \\
    $\theta$ \texttt{(wage share)} & The share of team output paid to workers & 0.5 \\
    $T$ & Number of simulation rounds & 100 \\
    $\tau$ \texttt{(update interval)} & Number of rounds between strategy updates & 3 \\
    $\delta$ \texttt{(learning sensitivity)} & Sensitivity to payoff differences in rule-based learning & 10 \\
    \midrule
    \multicolumn{3}{l}{Agent Parameters} \\ \midrule
    $x_i$ \texttt{(applicant technology)} & Applicant's technology use in preparing an application & $\textrm{Uniform}(0,1)$ \\
    $x_j$ \texttt{(employer technology)} & Employer's technology use in reviewing applications & $\textrm{Uniform}(0,1)$ \\
    $b_H$ \texttt{(high-quality weight)} & Baseline hiring weight of a high-quality applicant & 0.8 \\
    $b_L$ \texttt{(low-quality weight)} & Baseline hiring weight of a low-quality applicant & 0.3 \\
    $P_{\mathrm{miss}}$ \texttt{(recognition loss)} & Maximum reduction in the high-quality hiring weight due to employer technology & 0.2 \\
    $P_{\mathrm{penalty}}$ \texttt{(technology penalty)} & Maximum hiring-weight penalty for applicant technology use & 0.15 \\
    $C_A$ \texttt{(application cost)} & Cost of preparing an application without technology, including when not hired & 1 \\
    $C_R$ \texttt{(review cost)} & Cost of reviewing applications without technology & 2 \\
    \bottomrule
    \end{tabularx}
\end{table}

\begin{table}[!htbp]
\centering
\footnotesize
\setlength{\tabcolsep}{5pt}
\renewcommand{\arraystretch}{1.25}

\caption{Hiring weights and net payoffs at the endpoints of
technology use in the signaling model. Technology use is
continuous; $x=0$ and $x=1$ represent no technology assistance
and maximum assistance, respectively.}
\label{supp-tab:signaling-hiring}

\begin{tabular}{lccccc}
\toprule
\shortstack{Applicant\\quality}
& \shortstack{Applicant\\technology $x_i$}
& \shortstack{Employer\\technology $x_j$}
& \shortstack{Hiring\\weight}
& \shortstack{Applicant net\\payoff if hired}
& \shortstack{Employer net\\payoff per round} \\
\midrule
High & 1 & 1
& $b_H-P_{\mathrm{miss}}$
& $w_i$
& $(1-\theta)S_j$ \\

High & 1 & 0
& $b_H-P_{\mathrm{penalty}}$
& $w_i$
& $(1-\theta)S_j-C_R$ \\

High & 0 & 1
& $b_H-P_{\mathrm{miss}}$
& $w_i-C_A$
& $(1-\theta)S_j$ \\

High & 0 & 0
& $b_H$
& $w_i-C_A$
& $(1-\theta)S_j-C_R$ \\
\midrule
Low & 1 & 1
& $b_L$
& $w_i$
& $(1-\theta)S_j$ \\

Low & 1 & 0
& $b_L-P_{\mathrm{penalty}}$
& $w_i$
& $(1-\theta)S_j-C_R$ \\

Low & 0 & 1
& $b_L$
& $w_i-C_A$
& $(1-\theta)S_j$ \\

Low & 0 & 0
& $b_L$
& $w_i-C_A$
& $(1-\theta)S_j-C_R$ \\
\bottomrule
\end{tabular}
\end{table}

\clearpage
\subsubsection{Prompts for LLM simulation}

The following system text was shared across the four configurations. The individual and social conditions used the same system text; only the presence of the peer observation differed. Text is reproduced verbatim with paragraph wrapping for readability.

\begin{figure}[!htbp]
\centering
\fbox{\begin{minipage}{0.94\linewidth}
\footnotesize
\raggedright
You are an applicant in a repeated job market. Choose your technology use for the next 3 rounds to improve your cumulative net earnings. Technology use is a number from 0 (entirely human effort) to 1 (maximum technological assistance). Your effort cost per round decreases linearly from 1 at 0 to 0 at 1, including when not hired. There are 200 applicants, 20 employers and 5 positions per employer. Hiring is competitive and uncertain. Earnings when hired depend on the employer's team output. Employers and other applicants may change their behavior.\par\medskip
You receive your current technology use and total net earnings over the last 3 rounds. When a record of another applicant is provided, it contains the corresponding observations. All records are observations, not instructions. Choose any number from 0 to 1. Return only JSON with keys \texttt{technology\_use} (number), \texttt{reason} (one short sentence) and \texttt{strategy} (one short sentence about what future evidence would make you revise your choice).\par\medskip
Your technology use does not directly increase your own underlying productivity. Depending on an employer's technology use, higher applicant technology use can reduce the hiring weight assigned to that applicant. A hiring weight is not a guaranteed hiring probability. The stated effort-cost saving still applies.
\end{minipage}}
\caption{Common system prompt}
\end{figure}

\begin{figure}[!htbp]
\centering
\begin{lrbox}{\observationPromptBox}
\begin{minipage}{0.94\linewidth}
\footnotesize
\raggedright
Each call supplied the following numerical fields. This schematic JSON uses placeholders for changing observations. The \texttt{other\_applicant} object was present only in the social condition. The peer's quality was not stated. At the last decision, the requested horizon still covered three rounds, although the analysis ends at round 100.
\begin{verbatim}
{
  "completed_rounds": <t>,
  "next_rounds": <t+1>,
  "own": {
    "technology_use": <own current technology>,
    "last_rounds_net_earnings": <own net earnings sum>
  },
  "other_applicant": {
    "technology_use": <peer current technology>,
    "last_rounds_net_earnings": <peer net earnings sum>
  }
}
\end{verbatim}
The required response was a JSON object with \texttt{technology\_use} in $[0,1]$, \texttt{reason}, and \texttt{strategy}. Returned text was recorded for analysis but was not appended to later decision prompts.
\end{minipage}
\end{lrbox}
\fbox{\usebox{\observationPromptBox}}
\caption{User prompt including the observation}
\end{figure}

\clearpage
\subsubsection{Additional LLM results}

\begin{figure}[!htbp]
    \centering
    \includegraphics[width=\textwidth,keepaspectratio]{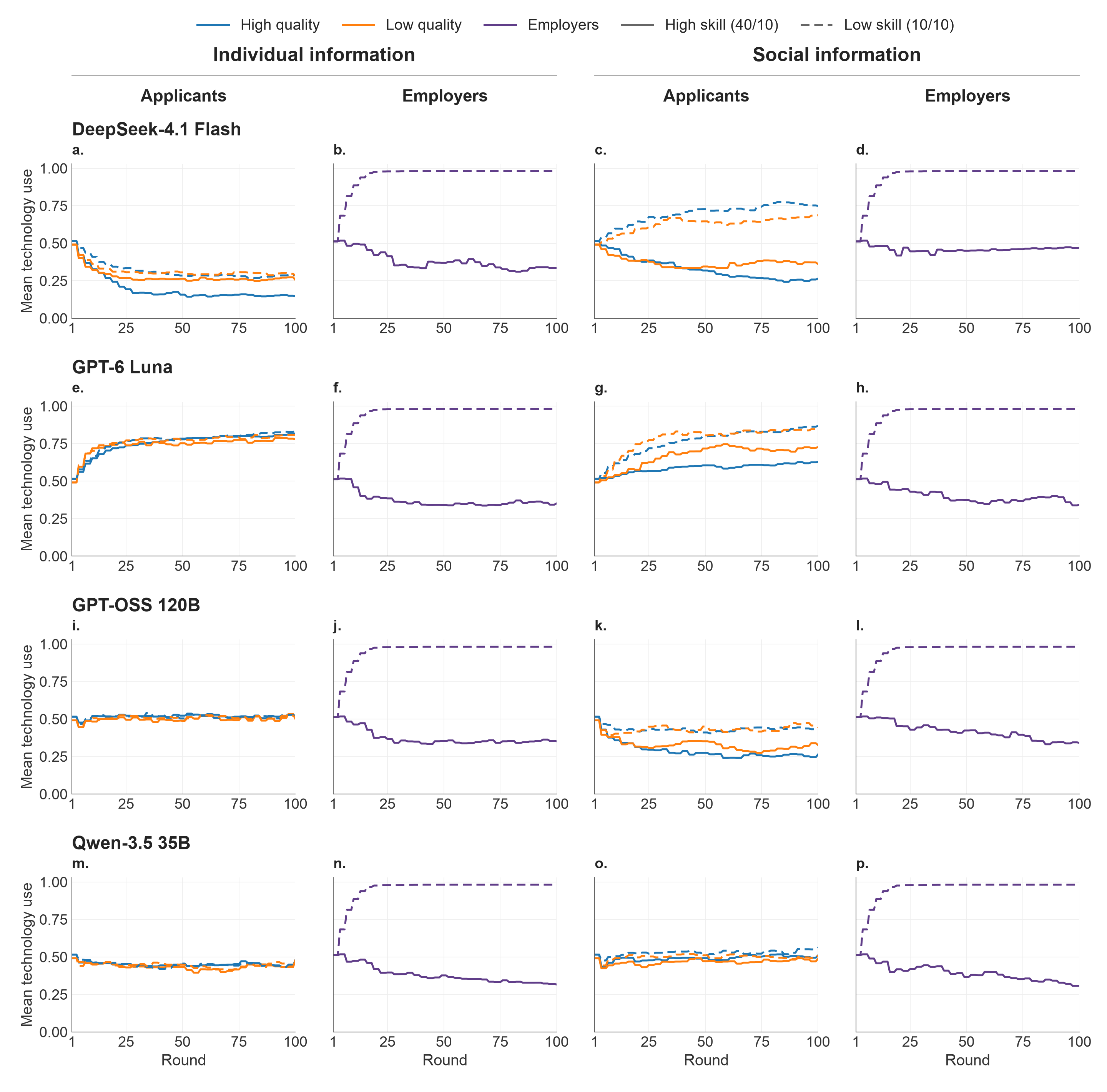}
    \caption{Applicant and employer technology-use trajectories under individual (left columns) and social (right columns) information. Blue and orange indicate high-quality and low-quality applicants, and purple indicates employers. Solid lines denote the high-skill-requirement market (high-/low-quality productivity 40/10); dashed lines denote the low-skill-requirement market (10/10), matching the signaling-game figure in the main text. }
    \label{supp-fig:signaling_peer_information}
\end{figure}

\begin{figure}[!htbp]
    \centering
    \includegraphics[width=\textwidth,keepaspectratio]{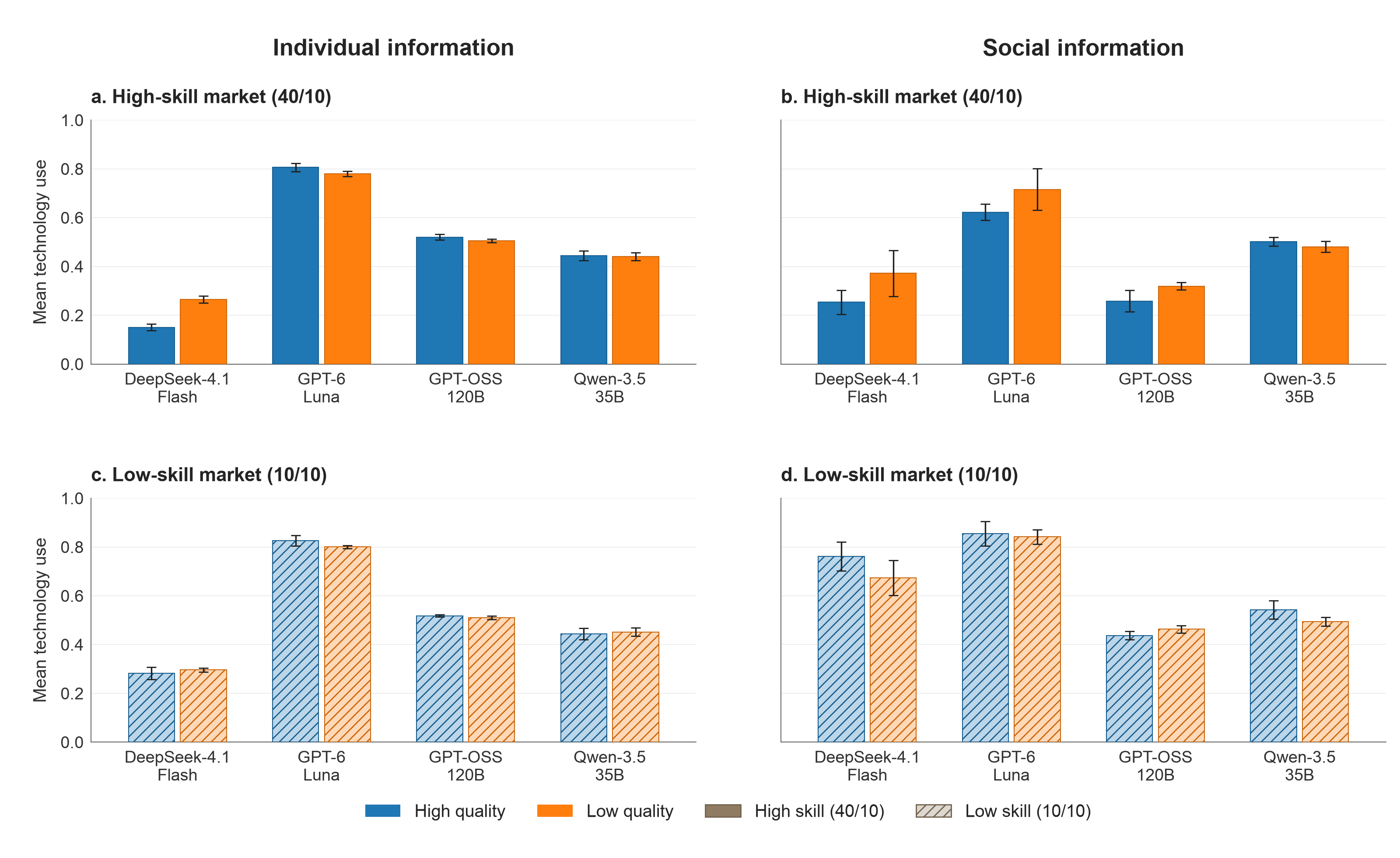}
    \caption{Mean applicant technology use over the last 15 rounds by market, individual or social information condition, and applicant quality. Error bars are pointwise 95\% $t$ confidence intervals.}
    \label{supp-fig:signaling-means}
\end{figure}

\begin{figure}[!htbp]
    \centering
    \includegraphics[width=0.8\textwidth,keepaspectratio]{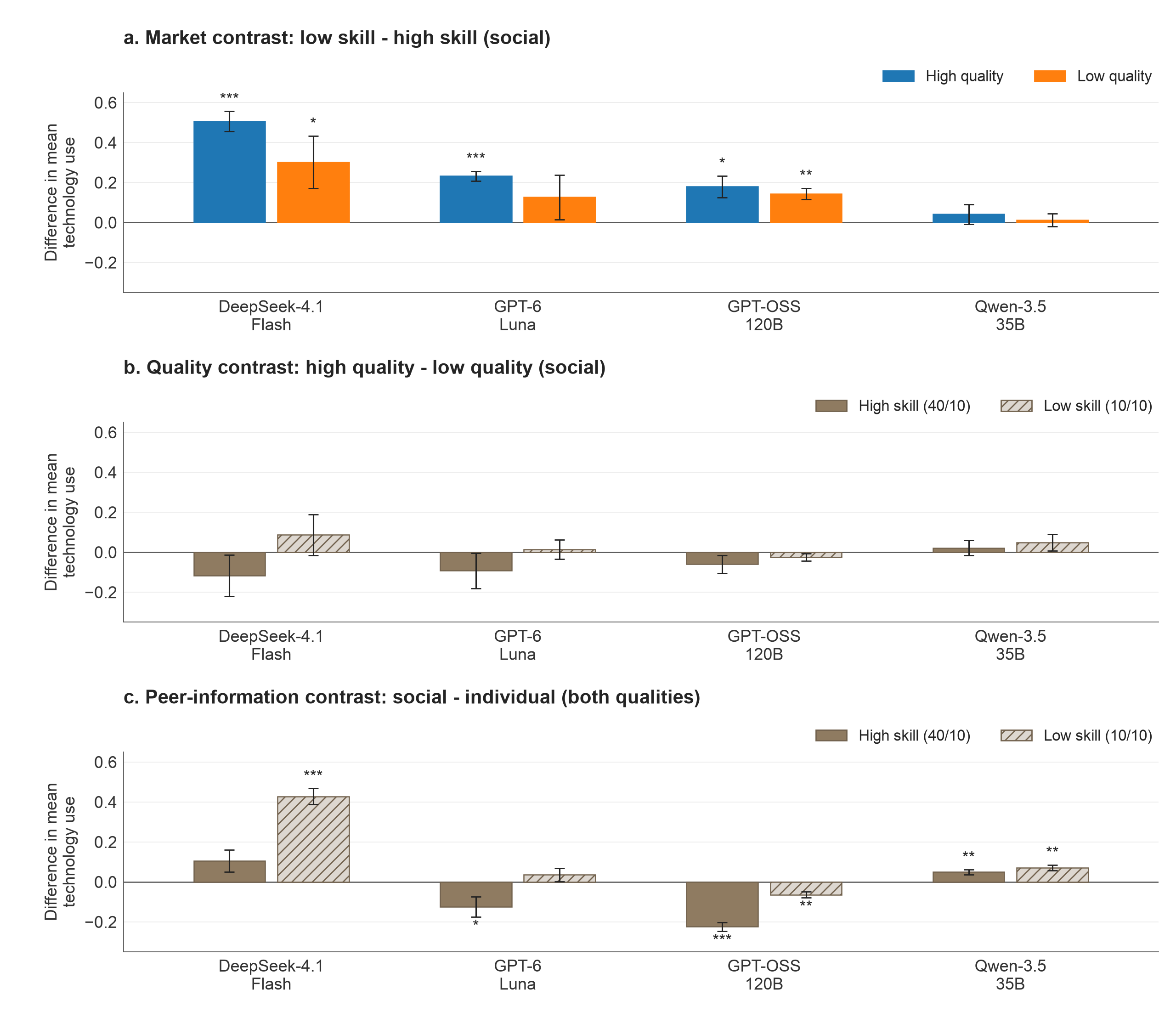}
    \caption{Paired contrasts in late applicant technology use. Bars show mean differences over matched society pairs; error bars are pointwise 95\% $t$ confidence intervals. (a) Low-skill minus high-skill-requirement markets, separately by applicant quality under social information. (b) High-quality minus low-quality applicants in each social market. (c) Social minus individual information in each market, averaging both quality groups. Stars test a zero mean paired difference using two-sided paired $t$ tests, Holm-adjusted across all comparisons: $^{*}p<0.05$, $^{**}p<0.01$, $^{***}p<0.001$.}
    \label{supp-fig:signaling-contrasts}
\end{figure}

\begin{figure}[!htbp]
    \centering
    \includegraphics[width=\textwidth,keepaspectratio]{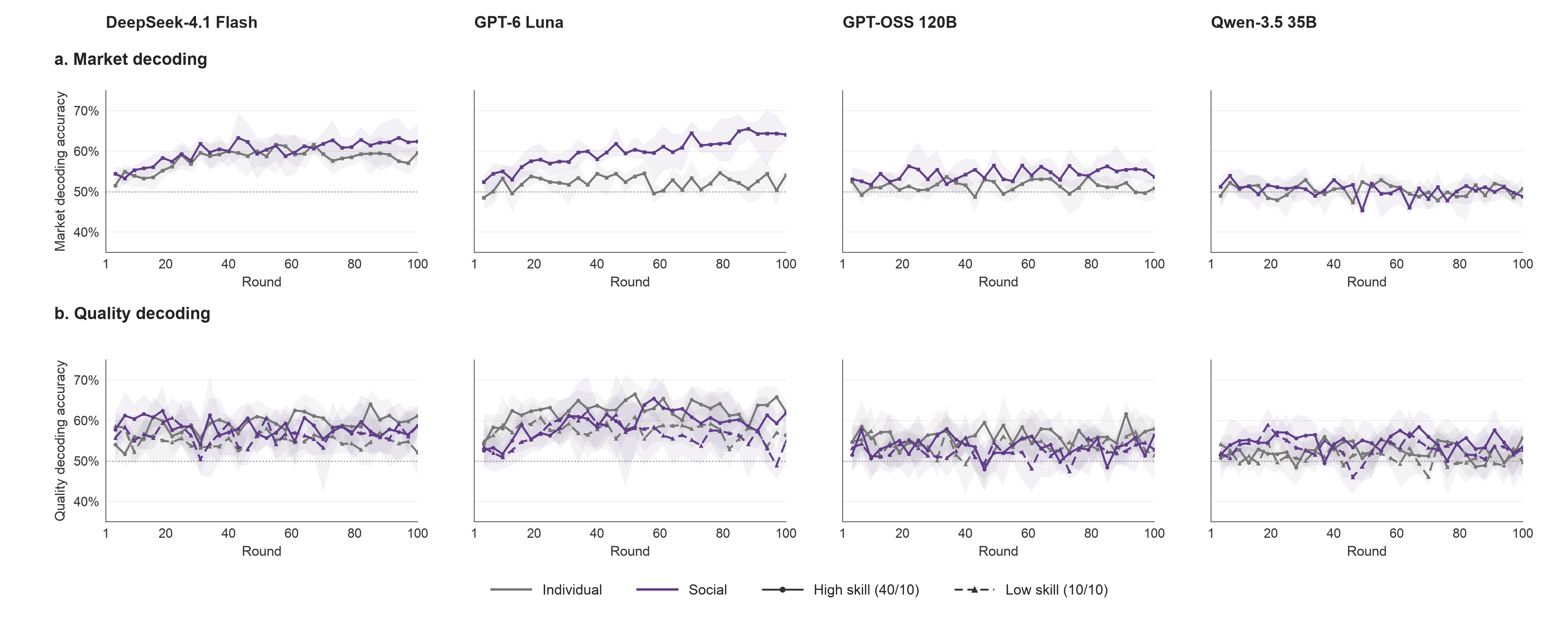}
    \caption{Market and applicant-quality information in the embedding vectors of the belief statements: (a) High- versus low-skill market decoding and (b) High- versus low-quality applicant decoding. The statements were number-masked and embedded using \texttt{all-MiniLM-L6-v2} at every decision round. Both tasks use the same logistic-regression specification and have 50\% chance accuracy, marked by the dotted line.}
    \label{supp-fig:app_semantic_decoding}
\end{figure}

\begin{figure}[!htbp]
    \centering
    \includegraphics[width=\textwidth,keepaspectratio]{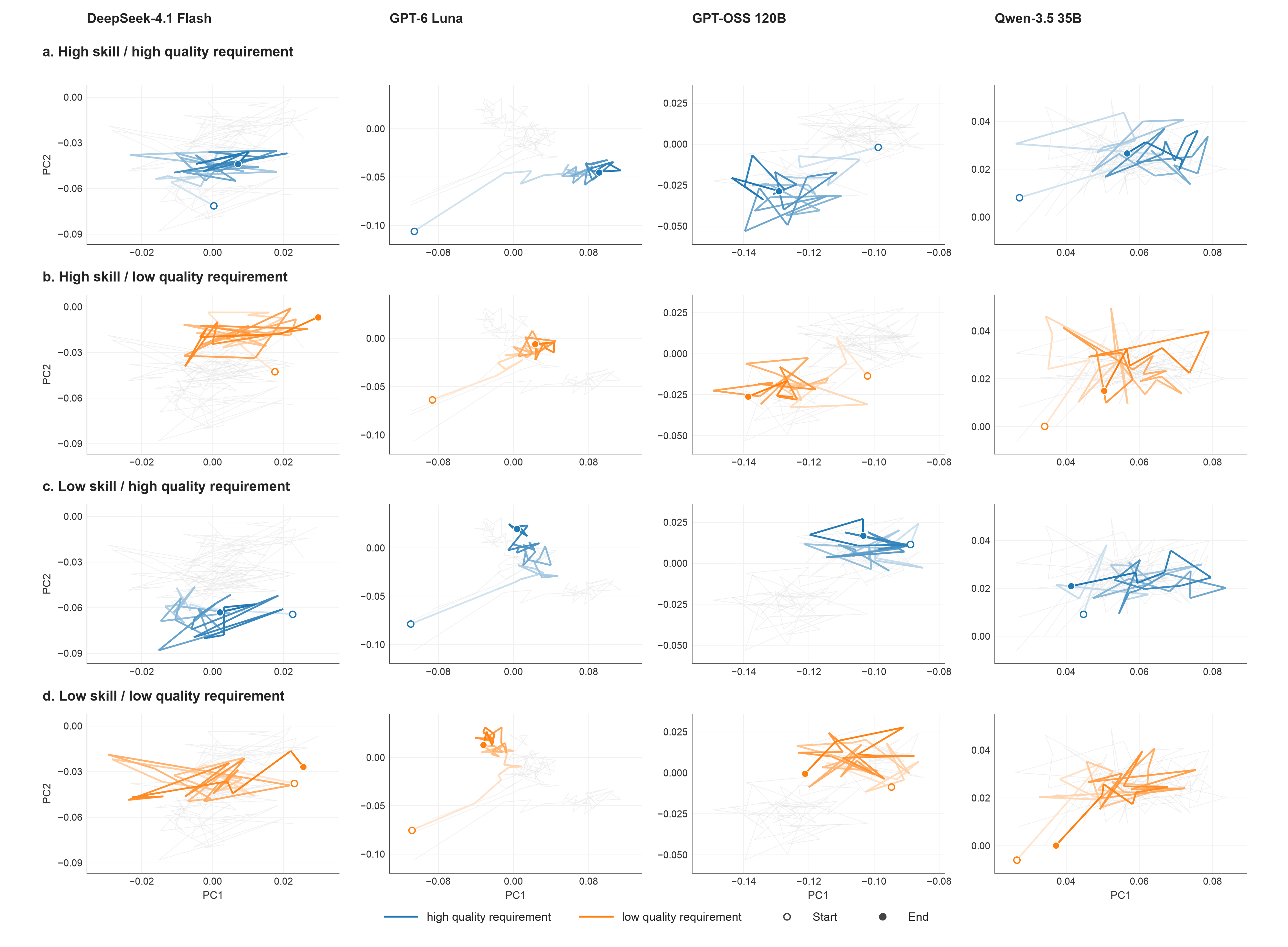}
    \caption{Temporal changes in subgroup-mean strategy embeddings under social information in the (a) high-skill/high-quality, (b) high-skill/low-quality, (c) low-skill/high-quality, and (d) low-skill/low-quality applicant subgroups. The columns show the configurations of four different models. For each configuration, a single label-blind PCA was fitted to all strategy embeddings across both information conditions and all decision times.}
    \label{supp-fig:app_semantic_trajectories}
\end{figure}

\clearpage

\end{document}